\documentclass[journal]{IEEEtran}
\usepackage{cite}
\usepackage{amsmath,amssymb,amsfonts,amsthm}
\usepackage{algorithm}
\usepackage{algpseudocode}
\usepackage{graphicx}
\usepackage{xcolor}
\usepackage{bm}
\usepackage{url}
\usepackage{booktabs}
\usepackage{pgfplots}
\pgfplotsset{compat=1.18}
\usepgfplotslibrary{groupplots}
\usetikzlibrary{calc,positioning}
\usepackage{threeparttable}
\newtheorem{theorem}{Theorem}
\newtheorem{lemma}{Lemma}
\newtheorem{proposition}{Proposition}
\newtheorem{corollary}{Corollary}
\newtheoremstyle{remarkstyle}{3pt}{3pt}{\normalfont}{0pt}{\itshape}{.}{.5em}{}
\theoremstyle{remarkstyle}
\newtheorem{remark}{Remark}
\newcommand{\bfH}{\mathbf{H}}
\newcommand{\bfh}{\mathbf{h}}
\newcommand{\bfx}{\mathbf{x}}

\newcommand{\bfI}{\mathbf{I}}
\newcommand{\bfR}{\mathbf{r}}

\newcommand{\calR}{\mathcal{R}}
\newcommand{\Delt}{\Delta}

\newcommand{\RZF}{\mathcal{R}^{\mathrm{ZF}}}
\newcommand{\Rrob}{\mathcal{R}^{\mathrm{rob}}}
\newcommand{\rMM}{R_{\mathrm{MM}}}

\newcommand{\E}{\mathbb{E}}
\newcommand{\Tr}{\mathrm{tr}}
\newcommand{\AM}{\mathsf{A}}
\newcommand{\GM}{\mathsf{G}}

\definecolor{CBlue}{RGB}{31,119,180}
\definecolor{COrange}{RGB}{214,95,14}
\definecolor{CGreen}{RGB}{44,160,44}
\definecolor{CRed}{RGB}{196,30,30}
\definecolor{CBlack}{RGB}{30,30,30}
\definecolor{CGray}{RGB}{130,130,130}
\definecolor{CBlueD}{RGB}{10,70,140}
\definecolor{colRZF}  {RGB}{161, 33, 33}
\definecolor{colWMMSE}{RGB}{ 80, 80, 80}
\definecolor{colGIM}  {RGB}{ 27,158,119}
\definecolor{colSOCP} {RGB}{ 33, 68,161}
\definecolor{colFLAT} {RGB}{180,165,  130}
\definecolor{set1}{RGB}{161,33,33}
\definecolor{set2}{RGB}{69,99,168}
\definecolor{set3}{RGB}{27,158,119}
\definecolor{set4}{RGB}{152,78,163}
\definecolor{set5}{RGB}{255,127,0}
\definecolor{set6}{RGB}{166,118,29}
\definecolor{set7}{RGB}{230,171,2}
\definecolor{set8}{RGB}{231,41,138}
\definecolor{colBP4}  {RGB}{161, 33, 33}
\definecolor{colSMS}  {RGB}{ 69, 99,168}
\definecolor{colSAGMS}{RGB}{ 27,158,119}

\usepackage[caption=false,font=footnotesize]{subfig}
\usepackage{titlesec}
\titlespacing*{\section}
  {0pt}{1.0ex plus 0.2ex minus 0.2ex}{0.5ex}
\titlespacing*{\subsection}
  {0pt}{0.8ex plus 0.2ex minus 0.2ex}{0.4ex}
\usepackage{needspace}
\begin{document}
\title{The Price of Max--Min Fairness in Massive MIMO:
An Exact Penalty Identity and a Universal Large-Array Constant}
\author{Hernan~X.~Cordova,~\IEEEmembership{Senior Member,~IEEE}
}
\markboth{PREPRINT}%
{Cordova: The Price of Max--Min Fairness in Massive MIMO}
\maketitle
\begin{abstract}
In massive multiple-input multiple-output (MIMO), guaranteeing every user a
common rate floor has a limited cost: max--min fairness (MMF) forgoes about one percent
of the rate at the operating point, so the fairness point is a safe default. We make this precise for zero-forcing (ZF). For every channel realization,
with no distributional assumption, the per-user fairness penalty equals the base-two
logarithm of the arithmetic-to-geometric-mean ratio of the inverse channel gains
whenever water-filling serves every user, and is an upper bound otherwise. In that
regime the penalty does not depend on the signal-to-noise ratio (SNR), and its
expectation shrinks with the array at a rate set by an exact large-array constant.
The relative price shrinks with both the array and the SNR, so the antennas meeting a
fairness target follow in closed form, not from a numerical study. We prove that,
under perfect CSI, the same large-array constant governs the standard linear precoders---ZF, regularized
ZF (RZF) and minimum mean-square error (MMSE)---regardless of precoder and SNR, up
to a vanishing finite-array correction. Under partial channel state information a
leakage-aware analysis gives a certified worst-case per-user floor, specific to ZF;
regularized precoders can drop below it when their residual interference amplifies
the channel error.
\end{abstract}
\section{Introduction}
\begin{table*}[t]
\centering\scriptsize
\caption{Notation. Vectors are bold lower case, matrices bold upper case.
Rates are in b/s/Hz throughout.}
\label{tab:notation}
\setlength{\tabcolsep}{3pt}
\renewcommand{\arraystretch}{1.0}
\begin{tabular}{@{}llp{4.7cm}llp{4.7cm}@{}}
\toprule
Symbol & Type & Meaning & Symbol & Type & Meaning\\
\midrule
$M,K$       & integers            & BS antennas, single-antenna users &
$\nu$       & integer             & array surplus $M{-}K{+}1$\\
$\bfH$      & $K{\times}M$ complex & channel; row $k$ is $\bfh_k^{H}$ &
$\bfh_k$    & $M{\times}1$ complex & channel of user $k$\\
$\rho$      & scalar, linear      & transmit SNR (sum power over noise) &
$\beta$     & scalar              & load $K/M$\\
$g_k$       & scalar $>0$         & ZF effective gain $1/[(\bfH\bfH^{H})^{-1}]_{kk}$ &
$\mathbf{P}_k$ & $M{\times}M$ proj.  & projector onto $\{\bfh_j\}_{j\neq k}^{\perp}$; $g_k{=}\|\mathbf{P}_k\bfh_k\|^2$\\
$\calR,\RZF$ & sets               & a rate region, and the ZF rate region &
$\bfR$      & $K{\times}1$ real   & rate vector, $\bfR\in\calR$\\
$\rMM$      & scalar              & max--min (MMF) rate of a region &
$R^{\rm eq}$ & scalar             & per-user sum-rate throughput $C_{\rm sum}^{\rm ZF}/K$\\
$\Delt$     & scalar $\ge0$       & fairness penalty $R^{\rm eq}{-}\rMM$ &
$C_{\rm th}(K)$ & scalar          & exact penalty constant $(K{-}1)/(2K\ln2)$\\
$\AM,\GM$   & scalars             & arithmetic and geometric means of $1/g_k$ &
$\psi(\cdot)$ & function          & digamma function\\
$\xi$       & scalar $>0$         & target on $\E[\Delt]$ for the antenna count &
$m,\alpha$  & scalars $\ge0$      & RZF deterministic-equivalent SINR, and RZF regularization\\
$\epsilon$  & scalar $\ge0$       & CSI error radius, $\|\bm e_k\|\le\epsilon$ &
$\bm e_k,\bm u_k$ & $M{\times}1$ complex & CSI error, and unit-norm nominal ZF beam of user $k$\\
$\hat g_k,a_k$ & scalars $\ge0$   & nominal ZF gain on the estimate and its robust surrogate &
$\tilde\rho$ & scalar $>0$        & leakage-deflated SNR $\rho/(1{+}\rho\epsilon^2)$\\
$\Rrob$     & convex compact      & leakage-aware robust ZF region (Lem.~\ref{lem:robust}) &
 & & \\
\bottomrule
\end{tabular}
\end{table*}
\label{sec:intro}
Massive multiple-input multiple-output (MIMO) systems deploy far more base
station (BS) antennas than there are users~\cite{bjornson2019,marzetta2010}.
Most precoder designs maximize the weighted sum-rate (WSR); the weighted
minimum mean-square error (WMMSE) algorithm~\cite{shi2011,christensen2008}
reaches a stationary point at per-iteration cost cubic in the antenna count,
reduced to linear in~\cite{zhao2023rethinking}. WSR is indifferent to \emph{which}
users benefit, so weak users may receive very low rates. Max-min fairness (MMF)
instead guarantees a common floor, the natural service model wherever a per-user
rate is contractual, e.g., ultra-reliable low-latency communication
(URLLC)~\cite{bennis2018} and min-rate slicing~\cite{afolabi2018}.
The average-rate cost of this guarantee is the \emph{price of
fairness}~\cite{bertsimas2011}.

\noindent\textbf{Our Thesis: in massive MIMO the price of fairness is small and has
a closed form.} The price of fairness collapses predictably as the array grows: the
relative sum-rate penalty of MMF over Zero-Forcing (ZF) equals the per-user fairness
penalty divided by the per-user sum rate, a closed form that shrinks with both the
array size and the signal-to-noise ratio (SNR). At a massive-MIMO operating
point---many more antennas than users, at a moderate-to-high SNR---it is a fraction
of a percent of the rate; it grows appreciably only where the system is doubly
stressed, under heavy load together with low SNR, and even that corner shrinks as the
array grows. The fairness point is therefore a safe default whose cost is known
before deployment: the number of antennas needed to meet a penalty target follows
from a closed-form expression rather than from a numerical study. The penalty
identity itself assumes no channel distribution---it holds verbatim under spatial
correlation and heterogeneous large-scale fading; we evaluate its large-array
constant in closed form for independent and identically distributed (i.i.d.)\
Rayleigh channels and extend it to leading order under correlation, show that under
perfect CSI the same constant governs the standard linear precoders used in practice,
and under partial channel state information (CSI) give a certified worst-case
per-user floor.

\noindent\textbf{Prior work.}
Over the dirty-paper-coding (DPC) capacity region the MMF rate is the
\emph{symmetric capacity}, characterized by Lee and Jindal~\cite{lee2006} via convex
optimization over an equivalent WSR problem and extended to minimum-power
quality-of-service (QoS) beamforming in~\cite{michel2007}. Under \emph{linear} precoding,
signal-to-interference-plus-noise ratio (SINR) balancing via uplink--downlink
duality~\cite{schubert2004} or second-order cone programming (SOCP)~\cite{wiesel2006}
solves max-min SINR exactly, at a cost growing with the array size. For multicast
or interference-coupled variants the problem is NP-hard and semidefinite relaxation
is exact only when tight~\cite{luo2010}; for massive-MIMO multicast, the design
of~\cite{sadeghi2018} is closed form under use-and-then-forget bounds. First-order methods for
large cell-free systems, mirror prox~\cite{farooq2022} and randomized
alternating direction method of multipliers (ADMM)~\cite{wang2025}, trade per-iteration cost for convergence rate, and
subgradient-ellipsoid hybrids are analyzed in~\cite{rodomanov2023}. Robust downlink
beamforming under ellipsoidal CSI
uncertainty~\cite{zheng2008robust} minimizes transmit power under fixed SINR
targets, rather than giving a closed-form fairness floor. Rate-splitting multiple
access (RSMA) changes the architecture, a common stream absorbing residual
interference~\cite{joudeh2016}, and a large recent line solves max-min or
efficiency problems in \emph{cell-free} RSMA systems across downlink, uplink,
unmanned aerial vehicle (UAV), sensing and low-resolution front
ends~\cite{si2023maxmin,mishra2022rs,camana2024isac,
bui2026fairness,sarker2026uplink,zheng2024se,zhang2025enhancing,obeng2024rsma};
our zero-forcing (ZF) analysis is complementary to that architecture. What none of
these provides is a \emph{closed-form characterization of the fairness penalty
itself}, which is this paper's objective: exact for ZF, and governed by the same
large-array constant for the regularized linear precoders (RZF, MMSE) used in
practice.

\noindent
In our prior work~\cite{cordova2026cl} we developed a ZF support-function reformulation, a deep-cut
ellipsoid solver for the max--min rate (MMR) of a convex region, and a preliminary
\emph{upper bound} on the ZF fairness penalty, and is cited wherever the ZF region or that
preliminary bound is used. Our work here is distinct and encompasses an \emph{exact} characterization, delivered in the contributions
below: the penalty is identified in closed form, its large-array constant is
evaluated exactly, the same constant is shown to govern the regularized precoders
used in practice (regularized ZF--RZF, and minimum mean-square error--MMSE), and a
guaranteed per-user floor is established under partial CSI. Throughout, the object
is the \emph{additive} per-user penalty, a difference of rates, distinct from the
conventional \emph{relative} price of fairness~\cite{bertsimas2011}; the additive
form is what admits the exact arithmetic--geometric-mean (AM--GM) identity. To our
knowledge no prior work derives such an additive identity, establishes the
large-array constant it shares across the standard linear precoders, or
characterizes the penalty under partial CSI. The contributions are the following.
\begin{enumerate}
\item[\textbf{R1}]  \emph{Exact ZF penalty identity and a finite-array bound}
      (Thms.~\ref{thm:identity},~\ref{thm:finite}): the penalty equals the base-two
      logarithm of the AM-GM ratio of the inverse ZF gains
      whenever the relaxed water-filling powers are nonnegative (strictly all-active
      above the threshold, with one or more tied weakest users at zero power on the
      boundary, Lem.~\ref{lem:active}) and is a strict upper bound below it; in that
      regime it does not depend on the transmit SNR. A
      non-asymptotic digamma bound that holds for \emph{every} array size, user
      count and SNR (sharpening the preliminary bound of~\cite{cordova2026cl}) then
      gives a finite-$M$ antenna count. The identity is algebraic in the realized
      gains: it assumes no channel distribution and holds accurately under spatial
      correlation and heterogeneous large-scale fading, being algebraic in the
      realized gains; we confirm this numerically under spatial correlation
      (Sec.~\ref{sec:sim_rob}). Only the closed-form \emph{value} of the large-array
      constant (R2) is specific to i.i.d.\ Rayleigh.
\item[\textbf{R2}] \emph{Exact large-array constant} (Thm.~\ref{thm:closed}): the array
      surplus times the expected penalty converges to an explicit constant, proved via
      an exact covariance of the ZF gains (Lem.~\ref{lem:cov}); this evaluates exactly
      the constant estimated empirically in~\cite{cordova2026cl}.
\item[\textbf{R3}] \emph{Precoder-invariant large-array constant}
      (Thm.~\ref{thm:universal}, Prop.~\ref{prop:mmse},
      Rem.~\ref{rem:de}, Sec.~\ref{sec:sim_rob}): under perfect CSI the large-array constant of R2 is
      the same for the standard linear precoders---ZF, RZF and MMSE---regardless of
      the precoder and the SNR, up to a finite-array correction that vanishes with the
      array, because a bounded regularizer is negligible against a large array. Hence
      ZF never beats the best linear precoder on any realization, and the fixed RZF
      and MMSE MMRs stay within a gap of the ZF floor that shrinks inversely
      with the SNR, matching the deterministic-equivalent prediction.
\item[\textbf{R4}]  \emph{Robust floor under partial CSI} (Lem.~\ref{lem:robust}, Thm.~\ref{thm:robust}):
      a leakage-aware ZF floor, certified for \emph{every} admissible channel error.
      The certified floor is specific to ZF. Under partial CSI the MMSE rate under a
      bounded error can drop below it at high load (Fig.~\ref{fig:robmmse}), because
      the residual interference MMSE tolerates amplifies the channel error where ZF
      nulls it, so regularization, stronger under perfect CSI, is not uniformly safe
      under bounded errors.
\item[\textbf{R5}] \emph{Closed-form price of fairness} (Prop.~\ref{prop:sacrifice},
      Thm.~\ref{thm:price}): the relative sum-rate penalty equals the per-user
      penalty divided by the per-user sum rate, whose expectation has a closed-form
      leading term that gives, in closed form, the number of antennas meeting a
      penalty target (Cor.~\ref{cor:provision}), without simulation.
\end{enumerate}

\noindent\emph{Intuition.} MMF is limited by the users with the weakest effective
channels, so the price it pays is set by how \emph{uneven} the ZF gains are: zero
when the inverse gains are equal, and otherwise the base-two logarithm of their
arithmetic-to-geometric-mean ratio. Massive arrays make fairness inexpensive because
the gains harden, their relative spread falling with the square root of the array
surplus under i.i.d.\ Rayleigh fading, so unevenness is common on small arrays and
rare on large ones. Table~\ref{tab:map} gives the scope and certainty of each result.
\begin{table}[t]
\caption{Scope and certainty of each result.}
\label{tab:map}
\centering\scriptsize\setlength{\tabcolsep}{3pt}\renewcommand{\arraystretch}{1.1}
\begin{threeparttable}
\begin{tabular}{@{}llllc@{}}
\toprule
Result & Precoder & Fading & CSI & Certainty\tnote{b}\\
\midrule
Thm.~\ref{thm:identity} (penalty identity) & ZF & any & perfect & \textbf{exact}\tnote{a} \\
Thm.~\ref{thm:finite} (antenna count) & ZF & i.i.d. & perfect & bound\\
Lem.~\ref{lem:cov} (gain cov.) & ZF & i.i.d. & perfect & \textbf{exact}\\
Thm.~\ref{thm:closed} (constant) & ZF & i.i.d. & perfect & asympt.\\
Thm.~\ref{thm:universal} (universal const.) & reg.\ linear & i.i.d. & perfect & asympt.\\
Prop.~\ref{prop:mmse} (opt.-linear) & linear & any & perfect & bound/asympt.\\
Rem.~\ref{rem:de} (RZF, MMSE) & reg.\ linear & i.i.d. & perfect & asympt./num.\tnote{c}\\
Thm.~\ref{thm:robust} (robust) & ZF & any & $\|\bm e_k\|\!\le\!\epsilon$ & bound\\
Prop.~\ref{prop:sacrifice} (relative price) & ZF & any & perfect & \textbf{exact}\\
Thm.~\ref{thm:price} (price decay) & ZF & i.i.d. & perfect & asympt.\\
\bottomrule
\end{tabular}
\begin{tablenotes}[flushleft]\scriptsize
\item[a] Exact in the feasible water-filling regime
$\rho\!\ge\!\sum_j(x_{\max}{-}x_j)$; an upper bound otherwise.
\item[b] \emph{exact} (identity on its
domain), \emph{bound} (one- or two-sided guarantee), \emph{asympt.} (leading order
in $M$ or $\rho$), \emph{approx.} (numerically validated heuristic).
\item[c] RZF and MMSE are upper-bounded by the optimal-linear result
(Prop.~\ref{prop:mmse}); their large-system gap to the ZF floor is the
deterministic equivalent (Rem.~\ref{rem:de}), validated in Fig.~\ref{fig:mmse}
and Table~\ref{tab:rob}. A particular regularized design need not beat ZF on a
given realization.
\end{tablenotes}
\end{threeparttable}
\end{table}

\noindent\textbf{Notation.} See Table~\ref{tab:notation}.
$(\cdot)^H$ is the conjugate transpose, $\AM,\GM$ the arithmetic and geometric
means of a positive vector 
and
$\Gamma(\nu,1)$ the unit-scale Gamma distribution.
\section{System Model and Problem Statement}
\label{sec:model}
Set $\bfh_k\!\in\!\mathbb{C}^M$, $\E[\bfx^H\bfx]{\le}1$, $\rho$ to be the SNR and $z_k{\sim}\mathcal{CN}(0,1)$. A BS with $M$ antennas serves $K$ single-antenna users:
\begin{equation}
  y_k=\sqrt{\rho}\,\bfh_k^H\bfx+z_k,\qquad k=1,\ldots,K,
  \label{eq:rx}
\end{equation}
Let
$\bfH{=}[\bfh_1,\ldots,\bfh_K]^H{\in}\mathbb{C}^{K\times M}$. Unless stated
otherwise: perfect CSI at the BS and the
receivers, i.i.d.\ Rayleigh fading
$[\bfH]_{kj}\!\sim\!\mathcal{CN}(0,1)$, and a static channel per coherence
block. A rate region $\calR\!\subset\!\mathbb{R}_+^K$ is a set of jointly
achievable rate vectors. Our object is the ZF region:
\begin{equation}
  \RZF=\Big\{\bfR\ge\mathbf{0}:\ \textstyle\sum_{k}\frac{2^{r_k}-1}{\rho g_k}\le1\Big\},
  \quad g_k\triangleq\frac{1}{[(\bfH\bfH^H)^{-1}]_{kk}},
  \label{eq:zfregion}
\end{equation}
with unit-norm ZF beams and powers $p_k$, $\sum_kp_k\!\le\!1$, so that
$r_k\!=\!\log_2(1{+}\rho p_kg_k)$; it is a sublevel set of a sum of convex
functions, hence convex, and compact. The robust region is deferred to
Sec.~\ref{sec:robust}. The MMR of $\calR$ is:
\begin{equation}
  \rMM(\calR)=\max_{\bfR\in\calR}\ \min_{k} r_k ,
  \label{eq:mmf}
\end{equation}
a convex program for convex $\calR$; for the ZF region it is the closed form of
Rem.~\ref{rem:dof}.
\begin{remark}[ZF gains]
\label{rem:dof}
For i.i.d.\ Rayleigh fading and $M{\ge}K$, each
$g_k{=}\|\mathbf{P}_k\bfh_k\|^2$, with $\mathbf{P}_k$ the projector onto
the orthogonal complement of $\{\bfh_j\}_{j\neq k}$, is marginally
$\Gamma(\nu,1)$ with $\nu\!\triangleq\!M{-}K{+}1$~\cite{couillet2011}:
mean and variance $\nu$, $\E[1/g_k]\!=\!1/(\nu{-}1)$ for $\nu\!>\!1$, and
$\E[\ln g_k]\!=\!\psi(\nu)$. In closed form,
$\rMM(\RZF)\!=\!\log_2\!\big(1{+}\rho/\sum_k g_k^{-1}\big)$, the equal-rate
water-filling allocation.
\end{remark}

\noindent\textbf{Scope.} The exact penalty identity (Sec.~\ref{sec:penalty})
assumes ZF, i.i.d.\ Rayleigh fading and perfect CSI, each being where a
closed form exists. Two additional studies each have their own result: RZF
and MMSE (Prop.~\ref{prop:mmse}, Rem.~\ref{rem:de}), and imperfect CSI
(Sec.~\ref{sec:robust}).
\begin{figure*}[tb]\centering
\centering
\begin{tikzpicture}\begin{groupplot}[group style={group size=2 by 1,horizontal sep=2.1cm},
width=0.92\columnwidth,height=4.75cm,grid=major,grid style={gray!22},
tick label style={font=\scriptsize},label style={font=\scriptsize},title style={font=\scriptsize},
legend cell align=left]
\nextgroupplot[xmode=log,ymode=log,xlabel={BS antennas $M$},ylabel={$\E[\Delta]$ [b/s/Hz]},
  title={(a) decay in the array},xmin=4.5,xmax=280,
  legend style={at={(0.03,0.04)},anchor=south west,font=\scriptsize,draw=none,fill=none,fill opacity=0.9,text opacity=1}]
\addplot[colBP4,very thick,dash pattern=on 5pt off 2.5pt] coordinates {(5,0.270505) (6,0.180337) (7,0.135253) (8,0.108202) (10,0.0772872) (12,0.0601123) (16,0.0416162) (20,0.0318242) (24,0.0257624) (32,0.0186555) (40,0.0146219) (48,0.0120225) (64,0.00886903) (96,0.00581732) (128,0.00432809) (256,0.00213838)};\addlegendentry{Thm.~\ref{thm:closed}}
\addplot[CBlue,thick,only marks,mark=o,mark size=2.6pt,mark options={line width=0.9pt}] coordinates {(5,0.200450) (6,0.148600) (7,0.117175) (8,0.096660) (10,0.071600) (12,0.056644) (16,0.040315) (20,0.030806) (24,0.025071) (32,0.018348) (40,0.014419) (48,0.011962) (64,0.008800) (96,0.005781) (128,0.004327) (256,0.002134)};\addlegendentry{Monte-Carlo}
\addplot[CBlack,thick,mark=triangle*,mark size=2.0pt] coordinates {(5,0.609949) (6,0.331296) (7,0.227232) (8,0.172868) (10,0.116894) (12,0.0882928) (16,0.059278) (20,0.0446148) (24,0.0357669) (32,0.0256091) (40,0.0199447) (48,0.0163322) (64,0.0119891) (96,0.00782653) (128,0.0058095) (256,0.0028606)};\addlegendentry{Thm.~\ref{thm:finite}}
\addplot[CGray,dotted,very thick] coordinates {(5,0.198146) (6,0.180882) (7,0.167464) (8,0.156648) (10,0.14011) (12,0.127903) (16,0.110767) (20,0.099073) (24,0.0904408) (32,0.0783241) (40,0.0700552) (48,0.0639513) (64,0.0553835) (96,0.0452204) (128,0.039162) (256,0.0276917)};\addlegendentry{$1/\sqrt{M}$ ref.}
\nextgroupplot[xlabel={users $K$ ($\nu{=}100$)},ylabel={$\nu\,\E[\Delta]$},
  title={(b) constant across load},
  legend style={at={(0.97,0.04)},anchor=south east,font=\scriptsize,draw=none,fill=white,fill opacity=0.9,text opacity=1}]
\addplot[colBP4,very thick] coordinates {(2,0.360674) (3,0.480898) (4,0.541011) (5,0.577078) (6,0.601123) (7,0.618298) (8,0.631179) (9,0.641198) (10,0.649213) (12,0.661151) (14,0.669831) (16,0.676322) (18,0.681345) (20,0.685345)};\addlegendentry{$\frac{K-1}{2K\ln2}$}
\addplot[CBlue,only marks,mark=*,mark size=2.2pt] coordinates {(2,0.3511) (3,0.4791) (4,0.5406) (5,0.5729) (6,0.5974) (7,0.6148) (8,0.6286) (9,0.6387) (10,0.6455) (12,0.6627) (14,0.6699) (16,0.6753) (18,0.6793) (20,0.6840)};\addlegendentry{Monte-Carlo}
\end{groupplot}
\end{tikzpicture}
\vspace{-0.15cm}
\caption{The ZF penalty ($\rho{=}10$\,dB, $2{\times}10^4$ realizations per
point). (a)~Penalty versus $M$ at $K{=}4$: the bound of Thm.~\ref{thm:finite}
holds at every $M$, the asymptote is Thm.~\ref{thm:closed}, and the dotted
$1/\sqrt{M}$ channel-hardening reference~\cite{hochwald2004,bjornson2017} is
anchored at $M{=}5$ so the curves start together and the decay rate is isolated.
(b)~Scaled penalty across load at $\nu{=}100$ tracks the constant of
Thm.~\ref{thm:closed}. Convergence versus $M$ for ZF with the regularized
precoders is Fig.~\ref{fig:universal}.}
\label{fig:pen}
\end{figure*}
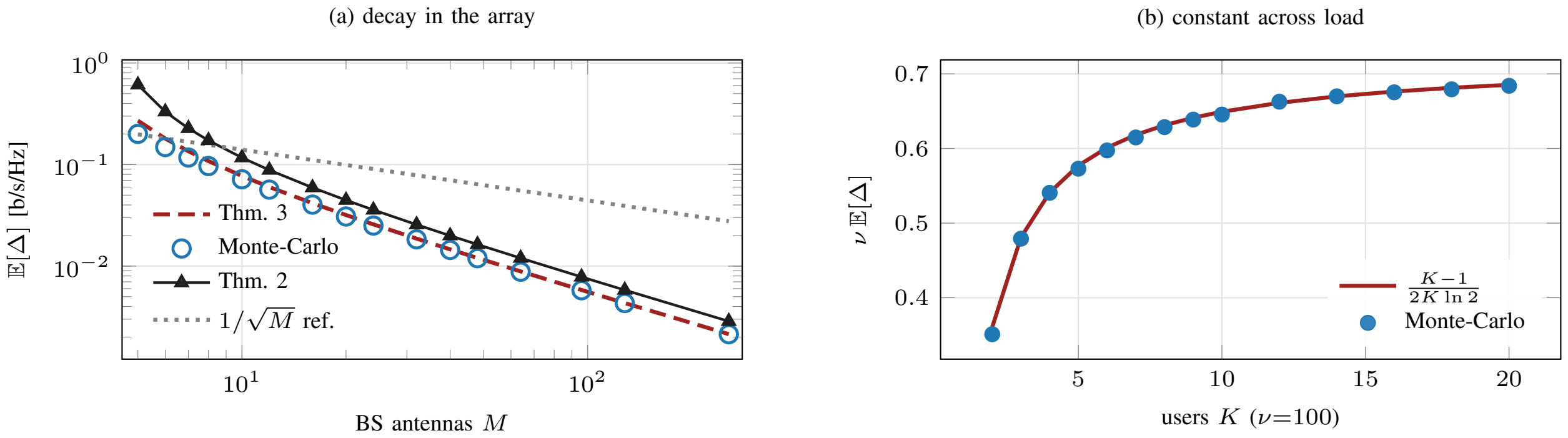
\section{The Zero-Forcing Fairness Penalty}
\label{sec:penalty}
We develop the identity for the ZF region first. It removes inter-user
interference exactly, so the per-user gains decouple and the penalty takes a
closed form in the gains alone; and it is the baseline against much of the massive-MIMO literature report
fairness, so the result is directly comparable. The regularized precoders used in
practice improve on the ZF rate across the tested ensembles, but that ordering is
not a per-realization guarantee: the \emph{optimal} linear precoder dominates ZF
on every channel (ZF lies in its feasible set, Prop.~\ref{prop:mmse}), whereas a
\emph{fixed} RZF or MMSE design need not beat ZF on an individual realization. The
ZF penalty is thus a conservative reference for the practical precoders in the
ensemble-mean and large-system sense, not a worst-case bound on each
(Sec.~\ref{sec:sim_rob}).
Write $R^{\rm eq}\!\triangleq\!\tfrac1K C_{\rm sum}^{\rm ZF}$ for the per-user
sum-rate throughput. The per-user fairness penalty of the ZF region is:
\begin{equation}
  \Delt\triangleq R^{\rm eq}{-}\rMM(\RZF)
  {=}\tfrac1K C_{\rm sum}^{\rm ZF}{-}\rMM(\RZF)\ {\ge}0,
  \label{eq:penalty_def}
\end{equation}
where $C_{\rm sum}^{\rm ZF}$ is the water-filling sum rate. We call $\Delt$ the
per-user \emph{fairness penalty} of the ZF region; the sum-versus-symmetric gap it
measures is the quantity~\cite{lee2006} studies for the DPC region. In~\cite{cordova2026cl}
we proved the \emph{bound} $\E[\Delt]{\le}C_{\rm pre}(K,\rho)/(M{-}K{+}1)$ with an
SNR-dependent constant $C_{\rm pre}$ that we only estimated numerically. Three
results sharpen this to an \emph{exact} per-realization identity (Thm.~\ref{thm:identity}), its
\emph{exact} SNR-independent constant $C_{\rm th}(K){=}(K{-}1)/(2K\ln2)$
(Thm.~\ref{thm:closed}), and the equality condition (Lem.~\ref{lem:active}). Let
$x_k\!\triangleq\!1/g_k$.
\begin{lemma}[All-active condition]
  \label{lem:active}
  Sum-rate water-filling over the gains $\{g_k\}$ allocates positive power to
  all $K$ users if and only if
  $\rho>\sum_{j}\big(x_{\max}-x_j\big)$, with $x_{\max}\!=\!\max_kx_k$.
\end{lemma}
\noindent This is the standard all-active (``no user cut off'') condition of
water-filling~\cite[\S5.5]{boyd2004}; we restate it because the exact-identity
regime of Thm.~\ref{thm:identity} is precisely the nonnegative water-filling regime
$\rho\!\ge\!\sum_j(x_{\max}{-}x_j)$---strictly all-active in its interior, and, at
the boundary, all-active except that one or more tied weakest users are served at
exactly zero power.
\noindent\emph{Proof:} Appendix~\ref{app:pf:active}.
\begin{theorem}[Exact penalty identity]
  \label{thm:identity}
  Set $\AM{=}\AM(\mathbf{x})$ and
$\GM{=}\GM(\mathbf{x})$. For every channel realization and every $\rho\!>\!0$,
  \begin{equation}
    \Delt\ \le\ \log_2\frac{\AM(\mathbf{x})}{\GM(\mathbf{x})},
    \qquad x_k=1/g_k,
    \label{eq:identity}
  \end{equation}
  Equality holds when the relaxed water-filling solution is feasible and
  nonnegative, i.e.\ $\rho\ge\sum_j(x_{\max}-x_j)$; the inequality is strict for
  $\rho<\sum_j(x_{\max}-x_j)$. For $\rho>\sum_j(x_{\max}-x_j)$ this coincides with
  the strictly \emph{all-active} regime of Lem.~\ref{lem:active}, where every user
  is served with positive power. At the boundary $\rho=\sum_j(x_{\max}-x_j)$ the
  equality still holds, but the solution is only a nonnegative relaxed solution,
  not strictly all-active: each user attaining $x_{\max}$ is served at exactly zero
  power. Throughout this regime $\Delt$ does not depend on
  $\rho$. Proof: See Appendix~\ref{app:pf:identity}.
\end{theorem}
\noindent
The penalty is thus a pure measure of the spread of the inverse ZF
gains: it vanishes iff all gains are equal, and by the AM--GM
inequality it is nonnegative. The identity~\eqref{eq:identity} attains this
spread measure with equality only in the nonnegative water-filling regime
(Lem.~\ref{lem:active}), and is a strict upper bound below threshold. Its second-order expansion in
$\delta_k{=}(g_k{-}\nu)/\nu$ is:
\begin{equation}
  \log_2\tfrac{\AM}{\GM}
  =\tfrac{1}{2\ln2}\cdot\tfrac1K\textstyle\sum_k(\delta_k{-}\bar\delta)^2
  +\mathcal{O}(\|\boldsymbol\delta\|^3),
  \label{eq:quad}
\end{equation}
i.e., to second order the penalty is $\tfrac{1}{2\ln2}$ times the empirical variance
of the normalized gain deviations $\delta_k$---its Hessian at
$\boldsymbol\delta\!=\!\mathbf{0}$ is the centering (mean-removal) projection
$(K\ln2)^{-1}(\bfI_K{-}\mathbf{1}\mathbf{1}^T/K)$, the quantitative form of the spread measure noted above.
\begin{theorem}[Non-asymptotic penalty bound]
  \label{thm:finite}
  For i.i.d.\ Rayleigh fading, every $K{\ge}2$, $M{\ge}K{+}1$ and
  $\rho{>}0$, we have:
  \begin{equation}
    \E[\Delt]\ {\le}\ \frac{\psi(\nu)-\ln(\nu-1)}{\ln 2}
    \ {<}\ \frac{1}{2(\nu-1)\ln2}.
    \label{eq:finite}
  \end{equation}
  Consequently, for any target $\xi{>}0$ (in b/s/Hz) on the expected penalty, the
  bound $\E[\Delt]\!\le\!\xi$ is guaranteed as soon as
  $M{\ge}K{+}1/(2\xi\ln2)$, and $\Delt{\to}0$ almost surely as
  $M{\to}\infty$. Proof: See Appendix~\ref{app:pf:finite}.
\end{theorem}
\begin{lemma}[Exact covariance of ZF gains]
  \label{lem:cov}
  For i.i.d.\ Rayleigh fading and $i\!\neq\!j$,
  $\mathrm{Cov}(g_i,g_j)\!=\!\nu/(\nu{+}2)$; hence the correlation
  coefficient is $1/(\nu{+}2)$ and
  $\E[\delta_i\delta_j]\!=\!1/[\nu(\nu{+}2)]$.
\end{lemma}
\noindent\emph{Proof:} Appendix~\ref{app:pf:cov}.
\begin{theorem}[Exact large-array constant]
  \label{thm:closed}
  For i.i.d.\ Rayleigh fading, fixed $K\!\ge\!2$ and fixed $\rho\!>\!0$, we have:
  \begin{equation}
    \lim_{M\to\infty}\nu\,\E[\Delt]=C_{\rm th}(K)\triangleq\frac{K-1}{2K\ln2}.
    \label{eq:Cth_closed}
  \end{equation}
\end{theorem}
\noindent\emph{Proof:} Appendix~\ref{app:pf:closed}.
\begin{remark}[Spatial correlation: exact identity, approximate constant]
\label{rem:corr}
The identity~\eqref{eq:identity} needs no channel distribution and so holds verbatim
under correlation (Sec.~\ref{sec:sim_rob}); only the \emph{value} of the constant is
i.i.d.-specific. A heuristic predicts its leading shift. To leading order the penalty
is half the relative dispersion of the inverse ZF gains,
$\Delt=\tfrac{1}{2\ln2}\,s_x^2/\bar x^2+\mathcal O(\delta^3)$ with $s_x^2$ the sample
variance of the $x_k$; approximating that dispersion by the Gram diagonal, whose
variance $\mathrm{Var}(G_{kk})\!=\!\Tr(\mathbf R^2)$ carries the correlation, suggests,
for a correlation sequence with $\Tr\mathbf R_M\!=\!M$, bounded spectral norm, and
$\Tr(\mathbf R_M^2)/M\!\to\!\tau$,
\begin{equation}
  \nu\,\E[\Delt]\ \approx\ C_{\rm th}(K)\,\frac{\Tr(\mathbf R^2)}{M}
  \ \xrightarrow{\ M\to\infty\ }\ \tau\,C_{\rm th}(K),
  \label{eq:Cth_corr}
\end{equation}
recovering~\eqref{eq:Cth_closed} at $\mathbf R\!=\!\mathbf I$ ($\tau{=}1$). This is an
empirical approximation, not a theorem: the step from the Gram diagonal to the
inverse-Gram gains is not proved. For the exponential correlation model
$R_{ij}\!=\!r^{|i-j|}$~\cite{loyka2001},
$\Tr(\mathbf R^2)/M\!\to\!(1{+}r^2)/(1{-}r^2)$, and the approximation tracks the
measured $r$-dependence to a few percent at large $M$ (within $2\%$ at $M\!=\!256$),
with finite-size deviations up to $\sim\!5$--$9\%$ at $M\!=\!64$, $r\!=\!0.7$
(Sec.~\ref{sec:sim_rob}).
\end{remark}
\subsection{A Closed-Form Price of Fairness and Antenna Provisioning}
\label{sec:price}
The penalty $\Delt$ is a per-user rate in b/s/Hz. The \emph{relative sum-rate penalty} of operating at the
fairness point instead of the sum-rate point is given by:
\begin{equation}
  S\ \triangleq\ \frac{C_{\rm sum}^{\rm ZF}-K\,\rMM(\RZF)}{C_{\rm sum}^{\rm ZF}}\ \in[0,1),
  \label{eq:sacdef}
\end{equation}
where $K\rMM(\RZF)$ is the sum rate delivered when every user is served at the
common MMF floor. The next identity ties this metric to the penalty
in closed form.
\begin{proposition}[Relative-penalty identity]
  \label{prop:sacrifice}
  For every channel realization and every $\rho\!>\!0$,
  \begin{equation}
    S\ =\ \frac{\Delt}{R^{\rm eq}},\qquad R^{\rm eq}=\tfrac1K C_{\rm sum}^{\rm ZF},
    \label{eq:sacid}
  \end{equation}
  and, in the all-active regime of Thm.~\ref{thm:identity},
  $S=\log_2(\AM/\GM)/R^{\rm eq}$. Hence $S$ is nonincreasing in $\rho$, and
  strictly decreasing whenever $\Delt\!>\!0$ (the numerator is SNR-independent
  while $R^{\rm eq}$ increases in $\rho$; if all gains coincide then
  $\Delt\!=\!S\!=\!0$); and $S\!\to\!0$ almost surely as $M{\to}\infty$. See Appendix~\ref{app:pf:sacrifice}.
\end{proposition}
\begin{remark}[Why $S\!=\!\Delt/R^{\rm eq}$ is the operational price]
\label{rem:price_metric}
$S$ is the price of the fairness \emph{criterion} at a fixed precoder. Here
$R^{\rm eq}\!=\!C_{\rm sum}^{\rm ZF}/K$ is the sum-rate-optimal ZF throughput
(equal-weight water-filling maximizes the ZF sum rate), so $S$ is exactly the sum-rate
fraction forgone by equalizing to the MMF floor \emph{within the deployed ZF system}.
It deliberately excludes the separate question of precoder choice: measuring instead
against a global capacity point (e.g.\ DPC) would fold the ZF-to-capacity gap into the
number and conflate the cost of fairness with the cost of using a linear precoder,
which we treat on its own axis (Thm.~\ref{thm:universal}, Rem.~\ref{rem:de}). For an
operator who has chosen ZF, $S$ is the quantity
actually budgeted.
\end{remark}
\begin{theorem}[Closed-form price of fairness]
  \label{thm:price}
  For i.i.d.\ Rayleigh fading, fixed $K\!\ge\!2$ and all-active water-filling, let
  $\bar R\!\triangleq\!\E[R^{\rm eq}]$ denote the (deterministic) expected
  equal-weight per-user rate. The expected penalty admits the large-array leading
  form:
  \begin{equation}
    \E[S]\ =\ \frac{C_{\rm th}(K)}{\nu\,\bar R}\,\big(1+o(1)\big),
    \qquad M\!\to\!\infty,
    \label{eq:price}
  \end{equation}
  where both sides are deterministic, and at high SNR
  $\bar R=\log_2(\rho/K){+}\psi(\nu)/\ln2+o(1)$, so
  $\E[S]{=}\mathcal{O}\!\big(1/(\nu\log\rho)\big)$: the price of fairness vanishes in
  the array surplus and in the SNR.
\end{theorem}
\noindent\emph{Proof:} See Appendix~\ref{app:pf:price}.
\begin{corollary}[Antenna count for a penalty target]
  \label{cor:provision}
  To leading order, the expected penalty reaches a target $s$ at an operating
  expected per-user rate $\bar R$ when:
  \begin{equation}
    \nu\ \approx\ \frac{C_{\rm th}(K)}{s\,\bar R},
    \qquad\text{i.e.}\quad
    M\ \approx\ \Big\lceil K-1+\frac{C_{\rm th}(K)}{s\,\bar R}\Big\rceil,
    \label{eq:provision}
  \end{equation}
  rounded up to an integer antenna count and requiring no simulation. This is an asymptotic
  estimate, not a finite-$M$ guarantee: equation~\eqref{eq:price} holds only up
  to a $(1{+}o(1))$ factor, so~\eqref{eq:provision} is accurate for large arrays
  and should be read as an estimate. A strict finite-$M$ antenna count for the
  absolute penalty follows instead from the non-asymptotic bound of
  Thm.~\ref{thm:finite} (cf.\ Rem.~\ref{rem:C}). See Appendix~\ref{app:pf:provision}.
\end{corollary}
\begin{remark}[Consequence]\label{rem:consequence} Because the reported percentage is $\Delt/R^{\rm eq}$
with $\E[\Delt]\!=\!\Theta(1/\nu)$ (Thm.~\ref{thm:finite}), it is \emph{provably}
small and shrinks with the array, and the antenna surplus for a target follows from
a formula---the leading-order estimate of Cor.~\ref{cor:provision} or the strict
finite-$M$ count of Thm.~\ref{thm:finite}---not a numerical study (validated in
Fig.~\ref{fig:price}, and under partial CSI in Sec.~\ref{sec:sim_rob}).
\end{remark}
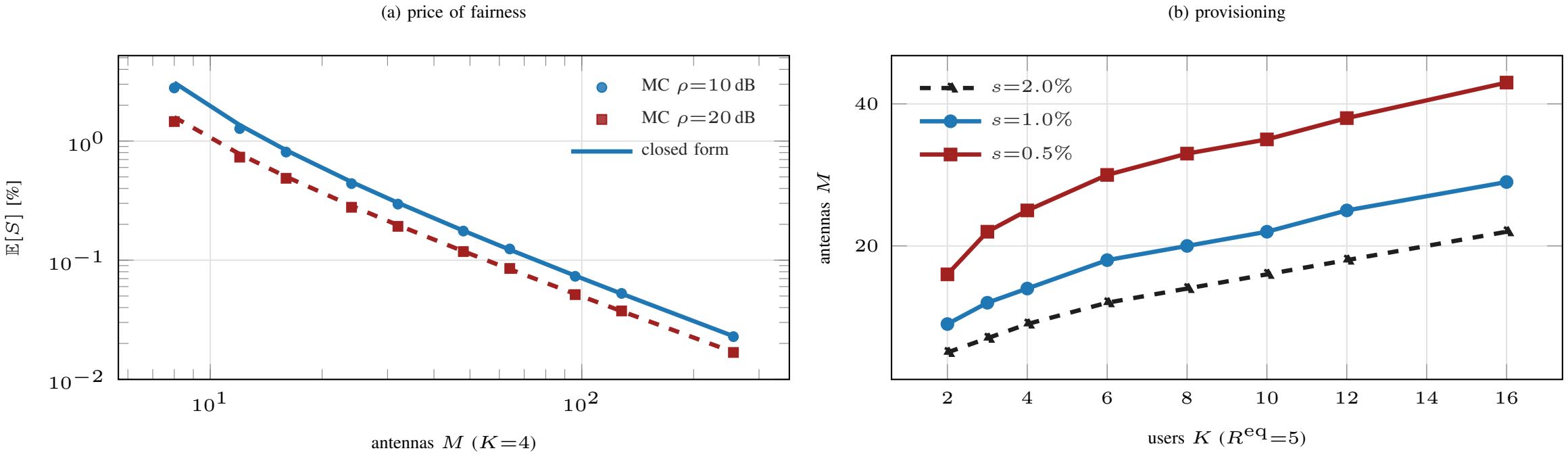
\begin{figure*}[t]\centering
\begin{tikzpicture}
\begin{groupplot}[group style={group size=2 by 1,horizontal sep=1.0cm},width=0.92\columnwidth,height=4.75cm,grid=major,grid style={gray!22},tick label style={font=\tiny},label style={font=\tiny},title style={font=\tiny},legend style={at={(0.5,0.32)},font=\tiny,draw=none,fill=none,fill opacity=0.85,inner sep=1.5pt},legend cell align=left]
\nextgroupplot[xmode=log,ymode=log,xlabel={antennas $M$ ($K{=}4$)},ylabel={$\mathbb{E}[S]$ [\%]},title={(a) price of fairness},legend pos=north east]
\addplot[CBlue,only marks,mark=*,mark size=1.3pt] coordinates {(8,2.7932) (12,1.2727) (16,0.8084) (24,0.4394) (32,0.2956) (48,0.1756) (64,0.1242) (96,0.0732) (128,0.0526) (256,0.0228)};\addlegendentry{MC $\rho{=}10$\,dB}
\addplot[colBP4,only marks,mark=square*,mark size=1.3pt] coordinates {(8,1.4579) (12,0.7328) (16,0.4870) (24,0.2781) (32,0.1924) (48,0.1181) (64,0.0852) (96,0.0514) (128,0.0375) (256,0.0168)};\addlegendentry{MC $\rho{=}20$\,dB}
\addplot[CBlue,very thick,no marks] coordinates {(8,3.0961) (12,1.3630) (16,0.8380) (24,0.4536) (32,0.3031) (48,0.1769) (64,0.1225) (96,0.0741) (128,0.0523) (256,0.0230)};\addlegendentry{closed form}
\addplot[colBP4,dashed,very thick,no marks,forget plot] coordinates {(8,1.5873) (12,0.7774) (16,0.5021) (24,0.2862) (32,0.1969) (48,0.1188) (64,0.0840) (96,0.0521) (128,0.0373) (256,0.0169)};
\nextgroupplot[xlabel={users $K$ ($R^{\rm eq}{=}5$)},ylabel={antennas $M$},title={(b) provisioning},legend pos=north west]
\addplot[CBlack,very thick,dashed, mark=triangle*,mark size=1.3pt] coordinates {(2,5) (3,7) (4,9) (6,12) (8,14) (10,16) (12,18) (16,22)};\addlegendentry{$s{=}2.0\%$}
\addplot[CBlue,very thick,mark=*,mark size=1.3pt] coordinates {(2,9) (3,12) (4,14) (6,18) (8,20) (10,22) (12,25) (16,29)};\addlegendentry{$s{=}1.0\%$}
\addplot[colBP4,very thick,mark=square*,mark size=1.3pt] coordinates {(2,16) (3,22) (4,25) (6,30) (8,33) (10,35) (12,38) (16,43)};\addlegendentry{$s{=}0.5\%$}
\end{groupplot}
\end{tikzpicture}
\vspace{-0.2cm}
\caption{(a)~Price of fairness $\E[S]$ versus antennas ($K{=}4$): markers are
Monte-Carlo over $5000$ channel realizations, lines the closed form
$C_{\rm th}(K)/(\nu \bar R)$ of Thm.~\ref{thm:price} with $\bar R{=}\E[R^{\rm eq}]$; the penalty falls
below $1\%$ by $M\!\approx\!16$ at $\rho{=}10$\,dB. (b)~Leading-order antenna
count~\eqref{eq:provision}: antennas $M$ estimated to bring the expected penalty
near $s$ at expected operating rate $\bar R{=}5$\,b/s/Hz, versus users
$K$---read from the closed form, with no simulation.}
\label{fig:price}
\end{figure*}
\begin{table}[t]
\caption{Design decisions: each result maps to a deployment decision and a number.}
\label{tab:design}
\centering\scriptsize\setlength{\tabcolsep}{3pt}\renewcommand{\arraystretch}{1.12}
\begin{tabular}{@{}p{2.1cm}p{1.75cm}p{3.9cm}@{}}
\toprule
Decision & Result & Formula / number\\
\midrule
Operating point & Prop.~\ref{prop:sacrifice}, Thm.~\ref{thm:price} &
default to MMF: cost $S{=}\Delt/R^{\rm eq}{=}\mathcal O(1/(\nu\log\rho))$, $\approx1\%$ at $M{\ge}32,\rho{\ge}10$\,dB\\
Antennas to deploy & Cor.~\ref{cor:provision}, Thm.~\ref{thm:finite} &
$M\!\approx\!K{-}1{+}C_{\rm th}(K)/(s\bar R)$ (estimate); Thm.~\ref{thm:finite} for strict count\\
Floor under partial CSI & Thm.~\ref{thm:robust} &
leakage-aware guaranteed floor vs error radius $\epsilon$\\
Practical precoder & Prop.~\ref{prop:mmse}, Thm.~\ref{thm:universal} &
RZF/MMSE share the ZF constant; gap $\mathcal{O}(1/\rho)$ to the ZF floor\\
\bottomrule
\end{tabular}
\end{table}
\begin{remark}[Antenna counts and the fitted constant]
\label{rem:C}
For $K{=}4$, $C_{\rm th}\!=\!3/(8\ln2)\!\approx\!0.541$; the fitted
$\widehat C\!=\!0.504$ of~\cite{cordova2026cl} is the average of $\nu\E[\Delt]$
over $M\!\in\![5,64]$, which approaches $0.541$ from below. For $\xi\!=\!0.01$\,b/s/Hz
and $K{=}4$, Thm.~\ref{thm:finite} gives $M\!=\!76$ (exact digamma) or $77$ (simple
form), while the asymptotic estimate $M\!\ge\!K{-}1{+}C_{\rm th}(K)/\xi$ gives $58$.
The two differ because Thm.~\ref{thm:finite} bounds $\E[\Delt]$ through Jensen's
inequality, inflating the constant from $C_{\rm th}(K)$ to $1/(2\ln2)$ (a factor
$K/(K{-}1)$) plus finite-$\nu$ slack: the estimate $58$ tracks the true mean but
carries no guarantee, while the count $76$ is a certified upper bound. 
\end{remark}
\begin{remark}[Validity window]
\label{rem:window}
Lem.~\ref{lem:active} makes the SNR-independence of $\Delt$ precise: it
fails only when $\rho{<}\sum_j(x_{\max}{-}x_j)$, i.e., at very low SNR or
small $\nu$, where water-filling switches users off and $\Delt$ falls
strictly below the identity~\eqref{eq:identity}.
\end{remark}
\section{Practical Linear Precoders and the Universal Constant}
\label{sec:mmse}
The exact theory above is stated for ZF, an idealized interference-nulling design.
Deployed systems use \emph{regularized} precoders. RZF and MMSE use
$\mathbf{W}_\alpha\!\propto\!\bfH^H(\bfH\bfH^H{+}\alpha\bfI)^{-1}$ with
$\alpha\!=\!c/\rho$: ZF is $c{=}0$, RZF $c{=}1$, and MMSE $c{=}K$, the latter being
the large-system optimum~\cite{wagner2012,sanguinetti2014}. The same single
convention $\alpha\!=\!c/\rho$ is used throughout. This section shows the ZF floor
describes these precoders to within $\mathcal{O}(1/\rho)$, so the exact penalty identity
transfers to the practical design.

\noindent\textbf{The regularized penalty, defined.} Unlike ZF, a fixed regularized
precoder leaves residual interference, so its rate region is interference-coupled
rather than a parallel-channel region. Write the unit-norm columns of
$\mathbf{W}_\alpha$ as $\{\mathbf{w}_k\}$ and the induced gains
$A_{kj}{\triangleq}|\bfh_k^H\mathbf{w}_j|^2$, with
$\mathrm{SINR}_k(\mathbf p){\triangleq}\rho p_kA_{kk}/(1{+}\rho\sum_{j\neq k}p_jA_{kj})$.
The regularized achievable region, having $\mathcal P{=}\{\mathbf p{\ge}\mathbf 0{:}\sum_kp_k\!\le\!1\}$-compact, is:
\begin{equation}
  \calR^{\rm reg}{=}\Big\{\bfR{\ge}\mathbf 0{:}\ r_k{\le}\log_2\!\big(1{+}\mathrm{SINR}_k(\mathbf p)\big)\ \text{for some}\ \mathbf p{\in}\mathcal P\Big\},
  \label{eq:regregion}
\end{equation}
Let $C_{\rm sum}^{\rm reg}\!=\!\max_{\bfR\in\calR^{\rm reg}}\sum_kr_k$
be its sum rate, $R^{\rm eq}_{\rm reg}\!=\!C_{\rm sum}^{\rm reg}/K$ the per-user
throughput, and $\rMM^{\rm reg}\!=\!\rMM(\calR^{\rm reg})$ its MMR; the
regularized penalty is $\Delt_{\rm reg}\!\triangleq\!R^{\rm eq}_{\rm reg}{-}\rMM^{\rm reg}$,
both operating points using the \emph{coupled} optimization over~\eqref{eq:regregion}.
``All-active'' means the sum-rate-optimal power $\mathbf p^\star$
of $\calR^{\rm reg}$ has $p^\star_k\!>\!0$ for all $k$; since the regularized SINR
coefficients differ from the ZF ones by a vanishing amount as $M\!\to\!\infty$
(App.~\ref{app:pf:universal} makes the orders precise), this holds on the same
high-probability event as the ZF all-active event (App.~\ref{app:pf:closed}), off
which the contribution to the scaled penalty is $o(1)$.
\begin{proposition}[ZF floor as a lower bound]
  \label{prop:mmse}
  Let $\rMM^\star$ be the MMR of the optimal linear precoder (joint
  beamformer and power design, attained by SINR
  balancing~\cite{schubert2004,wiesel2006}). Then
  $\rMM(\RZF)\!\le\!\rMM^\star$ for every channel realization, and if
  $K\!\le\!M$ with $\bfH$ of full row rank,
  $\rMM^\star\!-\!\rMM(\RZF)\!=\!\mathcal{O}(1/\rho)$ as $\rho\!\to\!\infty$. Proof: See Appendix~\ref{app:pf:mmse}.
\end{proposition}
\begin{proposition}[Fixed RZF/MMSE track the floor]
  \label{prop:practical}
  Let $\rMM^{\rm reg}$ be the MMR (under optimal power control) of a
  \emph{fixed} regularized precoder with $\alpha\!=\!c/\rho$, $c\!\ge\!0$ fixed
  (RZF, MMSE). For $K\!\le\!M$ with $\bfH$ of full row rank,
  \begin{equation}
    \big|\,\rMM^{\rm reg}-\rMM(\RZF)\,\big|=\mathcal{O}(1/\rho)\quad(\rho\!\to\!\infty),
    \label{eq:practical}
  \end{equation}
  so the ZF floor and the exact penalty identity (Thm.~\ref{thm:identity})
  describe the deployed precoder to order $1/\rho$. With Prop.~\ref{prop:mmse}, the
  certified ZF floor is within $\mathcal{O}(1/\rho)$ of \emph{both} the optimal
  linear precoder and the fixed regularized designs. Proof: See Appendix~\ref{app:pf:mmse}.
\end{proposition}
\begin{remark}[Large-system agreement]
\label{rem:de}
It is convenient here to write the loading in the normalized Gram model (channel
entries rescaled to variance $1/M$, so $\bfH\bfH^H$ has $\Theta(1)$ eigenvalues); the
paper's loading $\alpha{=}c/\rho$ then maps to a normalized loading
$\tilde\alpha{=}c/(M\rho)$, so fixed-$c$ RZF ($c{=}1$) has $\tilde\alpha{\to}0$ and
coincides with ZF to leading order, while the large-system MMSE-optimal loading
($c{=}K$, i.e.\ $\tilde\alpha{=}\beta/\rho$) is the only member of the family with a
nonvanishing normalized loading. In the fixed-ratio limit ($M,K{\to}\infty$ at ratio
$\beta$, equal powers) the MMSE-optimal-loaded SINR converges to the root $m$ of
$m{=}(\beta/\rho{+}\beta/(1{+}m))^{-1}$ and the ZF SINR to $(\rho/\beta)(1{-}\beta)$,
the i.i.d.\ specialization of the standard RZF/MMSE deterministic
equivalent~\cite{wagner2012,couillet2011}. Simulation matches these to finite-size
accuracy (Sec.~\ref{sec:sim_rob}), confirming~\eqref{eq:practical} in the
large-system regime.
\end{remark}
The $\mathcal{O}(1/\rho)$ gap says the regularized precoders stay \emph{close} to
the ZF floor. The next result is stronger: their fairness \emph{penalty}
obeys the same closed-form large-array limit.
\begin{theorem}[Precoder-invariant large-array constant]
  \label{thm:universal}
  Fix $K\!\ge\!2$, fix $c\!\ge\!0$ and let $\alpha\!=\!c/\rho$ (ZF $c{=}0$, RZF
  $c{=}1$, MMSE $c{=}K$), under i.i.d.\ Rayleigh fading, perfect CSI, fixed
  $\rho\!>\!0$ and the all-active regime of~\eqref{eq:regregion}. Then the
  regularized penalty $\Delt_{\rm reg}$ of~\eqref{eq:regregion} obeys the \emph{same}
  large-array limit as ZF,
  \begin{equation}
    \nu\,\E[\Delt_{\rm reg}]\ \longrightarrow\ C_{\rm th}(K)=\frac{K-1}{2K\ln2},
    \qquad M\!\to\!\infty,
    \label{eq:universal}
  \end{equation}
  the same SNR- and precoder-independent constant; the loading contributes
  only an $\mathcal{O}(1/M)$ finite-array correction. The scope is fixed-$K$, bounded
  loading $\alpha\!=\!c/\rho$ ($\alpha\rho\!=\!c$ fixed)---the deployed regime: the practical precoders all use a bounded $c$ (ZF $c{=}0$, RZF $c{=}1$,
  MMSE $c{=}K$), so $\alpha{\to}0$ with the SNR and the regularizer is negligible
  against the array. Excluded is fixed-\emph{ratio} loading
  $\alpha{\sim}\lambda_{\min}(\mathbf G)$ ($\alpha\rho\!\sim\!M$, the matched-filter
  regime), not used for interference-limited downlink because it does not null the
  inter-user channels (Rem.~\ref{rem:univrange}). The result is i.i.d.\ Rayleigh with
  perfect CSI; correlation and CSI error are handled by the identity (R1) and the
  robust floor (Sec.~\ref{sec:robust}). Proof: See Appendix~\ref{app:pf:universal}.
\end{theorem}
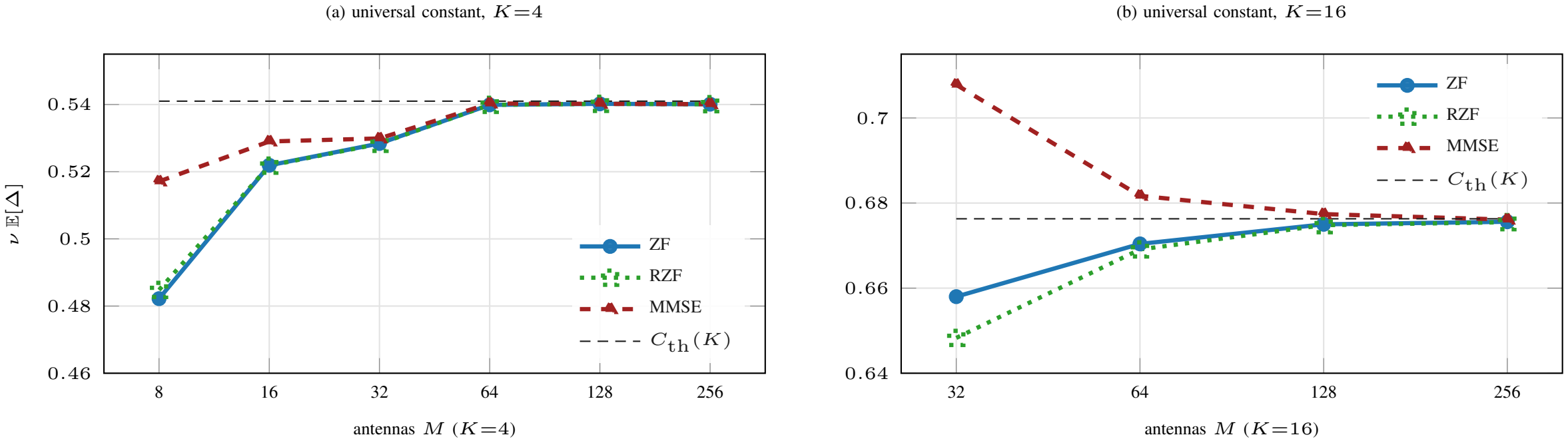
\begin{figure*}[tb]\centering
\begin{tikzpicture}
\begin{groupplot}[group style={group size=2 by 1,horizontal sep=1.35cm},
width=0.92\columnwidth,height=4.75cm,grid=major,grid style={gray!22},
tick label style={font=\tiny},label style={font=\tiny},title style={font=\tiny},
legend style={font=\tiny,draw=none,fill=white,fill opacity=0.9,inner sep=1.5pt},legend cell align=left]
\nextgroupplot[xmode=log,xlabel={antennas $M$ ($K{=}4$)},ylabel={$\nu\,\mathbb{E}[\Delta]$},
  title={(a) universal constant, $K{=}4$},legend pos=south east,ymin=0.46,ymax=0.555,
  xtick={8,16,32,64,128,256},xticklabels={8,16,32,64,128,256}]
\addplot[CBlue,very thick,mark=*,mark size=1.5pt] coordinates {(8,0.4822)(16,0.5219)(32,0.5284)(64,0.5399)(128,0.5402)(256,0.5401)};\addlegendentry{ZF}
\addplot[CGreen,very thick,dotted, mark=square,mark size=2.0pt] coordinates {(8,0.4848)(16,0.5218)(32,0.5283)(64,0.5399)(128,0.5402)(256,0.5401)};\addlegendentry{RZF}
\addplot[colBP4,very thick,dashed, mark=triangle*,mark size=1.6pt] coordinates {(8,0.5171)(16,0.5290)(32,0.5299)(64,0.5403)(128,0.5402)(256,0.5401)};\addlegendentry{MMSE}
\addplot[CBlack,densely dashed,no marks] coordinates {(8,0.5410)(256,0.5410)};\addlegendentry{$C_{\rm th}(K)$}
\nextgroupplot[xmode=log,xlabel={antennas $M$ ($K{=}16$)},
  title={(b) universal constant, $K{=}16$},legend pos=north east,ymin=0.64,ymax=0.715,
  xtick={32,64,128,256},xticklabels={32,64,128,256}]
\addplot[CBlue,very thick,mark=*,mark size=1.5pt] coordinates {(32,0.6580)(64,0.6704)(128,0.6750)(256,0.6756)};\addlegendentry{ZF}
\addplot[CGreen,very thick,dotted, mark=square,mark size=2.0pt] coordinates {(32,0.6483)(64,0.6691)(128,0.6748)(256,0.6755)};\addlegendentry{RZF}
\addplot[colBP4,very thick,dashed,mark=triangle*,mark size=1.6pt] coordinates {(32,0.7078)(64,0.6817)(128,0.6774)(256,0.6761)};\addlegendentry{MMSE}
\addplot[CBlack,densely dashed,no marks] coordinates {(32,0.6763)(256,0.6763)};\addlegendentry{$C_{\rm th}(K)$}
\end{groupplot}
\end{tikzpicture}
\vspace{-0.2cm}
\caption{Universal price-of-fairness constant (i.i.d.\ Rayleigh, $\rho{=}10$\,dB,
$2{\times}10^4$ channel realizations; cross-validated on two independent machines).
For ZF, RZF and MMSE the scaled expected penalty $\nu\E[\Delt]$ converges to the
\emph{same} constant $C_{\rm th}(K)$ (Thm.~\ref{thm:universal}); the curves are
indistinguishable beyond $M\!\approx\!2K$, the only departure being MMSE's positive
$\mathcal{O}(1/M)$ offset at small arrays.}
\label{fig:universal}
\end{figure*}
\begin{remark}[Range over which the constant is flat]
\label{rem:univrange}
Across the practical loading range the constant barely moves: the measured
$\nu\E[\Delt]$ stays within $2\%$ of $C_{\rm th}(4)$ for $\alpha\rho\!\in\![0,16]$
and over $-5$ to $25$\,dB SNR (Sec.~\ref{sec:sim_rob}), departing only in the
matched-filter regime $\alpha\rho\!\gtrsim\!64$---so the same constant describes the
regularized precoders deployed in practice.
\end{remark}
\section{A Robust Floor under Partial CSI}
\label{sec:robust}
The BS knows $\hat{\bfH}$, and the true channel is
$\bfh_k{=}\hat{\bfh}_k{+}\mathbf{e}_k$ with $\|\mathbf{e}_k\|{\le}\epsilon$
(an ellipsoidal set $\mathbf{e}_k^H\mathbf{Q}_k\mathbf{e}_k{\le}1$ is covered
with $\epsilon{=}\lambda_{\min}(\mathbf{Q}_k)^{-1/2}$~\cite{zheng2008robust}).
The BS uses unit-norm ZF beams $\mathbf{u}_k$ designed on $\hat{\bfH}$, so
$\hat{\bfh}_j^H\mathbf{u}_k\!=\!0$ for $j\!\neq\!k$ and
$|\hat{\bfh}_k^H\mathbf{u}_k|^2\!=\!\hat g_k$. Each receiver knows its own
effective channel and treats the residual interference caused by the CSI error
as noise. This is a deliberate worst-case modeling choice: it makes the
resulting rate an achievable guarantee rather than an optimistic target, and
any receiver that instead decoded part of that interference could only do
better than this floor.
\begin{remark}[Why an intersection of regions is not a guarantee]
The set $\bigcap_{\mathbf{E}}\RZF(\hat{\bfH}{+}\mathbf{E})$ is convex and
compact, but a rate vector in it may require a \emph{different} transmit
strategy for each error $\mathbf{E}$, which the BS does not know. It is
therefore an outer (optimistic) region. A guarantee requires one strategy
that works for every admissible error, which is given by Lem.~\ref{lem:robust}.
\end{remark}
\begin{lemma}[Leakage-aware robust ZF region]
  \label{lem:robust}
  For powers $\mathbf{p}\!\ge\!\mathbf{0}$ with $\sum_kp_k\!\le\!1$ and every
  admissible error,
  \begin{equation}
    \mathrm{SINR}_k\ \ge\ \frac{\rho\,p_k\,a_k}{1+\rho\epsilon^2},
    \qquad a_k\triangleq\big(\sqrt{\hat g_k}-\epsilon\big)_+^2 .
    \label{eq:robust_sinr}
  \end{equation}
  Hence the region $\calR^{\rm rob}$, defined as $\RZF$ in~\eqref{eq:zfregion}
  with $g_k$ replaced by $a_k$ and $\rho$ replaced by
  $\tilde\rho\!=\!\rho/(1{+}\rho\epsilon^2)$, is achievable for every
  admissible error, convex and compact. Proof: See Appendix~\ref{app:pf:robustlem}.
\end{lemma}
\begin{theorem}[Robust MMF floor]
  \label{thm:robust}
  On the robust region $\calR^{\rm rob}$ of Lem.~\ref{lem:robust}, when
  $\min_k a_k{>}0$, the MMR has the closed form
  $\rMM^{\rm rob}\!=\!\log_2\big(1{+}\tilde\rho/\sum_ka_k^{-1}\big)$, a rate that
  every user attains for every admissible error. If $\min_k a_k{=}0$ --- an
  error radius large enough to erase a user's guaranteed signal,
  $\epsilon\!\ge\!\sqrt{\hat g_k}$ for some $k$ --- the floor is vacuous,
  $\rMM^{\rm rob}{=}0$. Proof: See Appendix~\ref{app:pf:robustthm}.
\end{theorem}
\noindent Dropping the leakage term (using $a_k$ with $\rho$ instead of
$\tilde\rho$) does \emph{not} give a guarantee: for the radial error
$\mathbf{e}_k\!=\!{-}\epsilon\mathbf{u}_k$ the achieved minimum rate falls below it
on every channel tested (Sec.~\ref{sec:sim_rob}), whereas Thm.~\ref{thm:robust}
holds against \emph{every} admissible error. The trace bound in
Lem.~\ref{lem:robust} is conservative, charging all $K{-}1$ interferers their
worst case at once (loose by up to a factor $K{-}1$). A tighter power-dependent
bound gives a nonseparable region whose robust oracle is more involved, which we
do not pursue here. The RZF and MMSE precoders are treated directly in
Sec.~\ref{sec:sim_rob} (Fig.~\ref{fig:mmse}, Table~\ref{tab:rob}): under perfect
CSI, across the tested ensembles regularization improves on the ZF rate, so the ZF
floor is a conservative reference for them in that sense, though not a
per-realization floor for any fixed regularized design.
\begin{figure}[tb]\centering
\begin{tikzpicture}
\begin{axis}[width=0.98\columnwidth,height=4.35cm,grid=major,grid style={gray!22},tick label style={font=\scriptsize},label style={font=\scriptsize},legend style={font=\tiny,draw=none,fill=white,fill opacity=0.9,text opacity=1,legend columns=-1,at={(0.01,1.18)},anchor=north west},legend cell align=left,xlabel={worst-user rate [b/s/Hz] ($M{=}32$, $\rho{=}10$\,dB); solid MMF, dashed sum-rate},ylabel={CDF},xmin=2,xmax=6.6,ymin=0,ymax=1]
\addplot[CBlue,very thick] coordinates {(5.7215,0.0020) (5.8646,0.0232) (5.9098,0.0444) (5.9609,0.0868) (6.0088,0.1503) (6.0550,0.2351) (6.0917,0.3199) (6.1238,0.4046) (6.1547,0.4894) (6.1851,0.5742) (6.2159,0.6589) (6.2502,0.7437) (6.2897,0.8285) (6.3430,0.9132) (6.4266,0.9768) (6.5405,0.9980)};\addlegendentry{$K{=}4$}
\addplot[CBlue,dashed,thick,forget plot] coordinates {(5.2032,0.0020) (5.4456,0.0232) (5.5708,0.0656) (5.6377,0.1080) (5.6848,0.1503) (5.7415,0.2139) (5.7995,0.2987) (5.8487,0.3834) (5.9035,0.4894) (5.9558,0.5954) (6.0115,0.7013) (6.0593,0.7861) (6.1186,0.8709) (6.1839,0.9344) (6.2625,0.9768) (6.3964,0.9980)};
\addplot[COrange,very thick] coordinates {(4.6032,0.0020) (4.7211,0.0232) (4.7831,0.0656) (4.8308,0.1291) (4.8712,0.2139) (4.9018,0.2987) (4.9291,0.3834) (4.9543,0.4682) (4.9784,0.5530) (5.0025,0.6377) (5.0285,0.7225) (5.0590,0.8073) (5.0984,0.8920) (5.1494,0.9556) (5.2719,0.9980)};\addlegendentry{$K{=}8$}
\addplot[COrange,dashed,thick,forget plot] coordinates {(3.8620,0.0020) (4.1260,0.0232) (4.2493,0.0656) (4.3435,0.1291) (4.4201,0.2139) (4.4763,0.2987) (4.5251,0.3834) (4.5689,0.4682) (4.6103,0.5530) (4.6505,0.6377) (4.6930,0.7225) (4.7422,0.8073) (4.8024,0.8920) (4.8753,0.9556) (5.0443,0.9980)};
\addplot[CBlack,very thick] coordinates {(3.1018,0.0020) (3.2252,0.0232) (3.2888,0.0656) (3.3352,0.1291) (3.3766,0.2139) (3.4093,0.2987) (3.4366,0.3834) (3.4608,0.4682) (3.4848,0.5530) (3.5089,0.6377) (3.5348,0.7225) (3.5655,0.8073) (3.6040,0.8920) (3.6524,0.9556) (3.7643,0.9980)};\addlegendentry{$K{=}16$}
\addplot[CBlack,dashed,thick,forget plot] coordinates {(2.0428,0.0020) (2.3487,0.0232) (2.5029,0.0656) (2.6109,0.1291) (2.7011,0.2139) (2.7679,0.2987) (2.8250,0.3834) (2.8743,0.4682) (2.9217,0.5530) (2.9691,0.6377) (3.0185,0.7225) (3.0739,0.8073) (3.1424,0.8920) (3.2233,0.9556) (3.4057,0.9980)};
\end{axis}
\end{tikzpicture}
\vspace{-0.2cm}
\caption{Empirical cumulative distribution function (CDF) of the worst-user rate, MMF (solid) versus sum-rate
operation (dashed), for $K{=}4,8,16$ ($M{=}32$, $\rho{=}10$\,dB, $4{\times}10^4$
channels).}
\label{fig:value}
\end{figure}
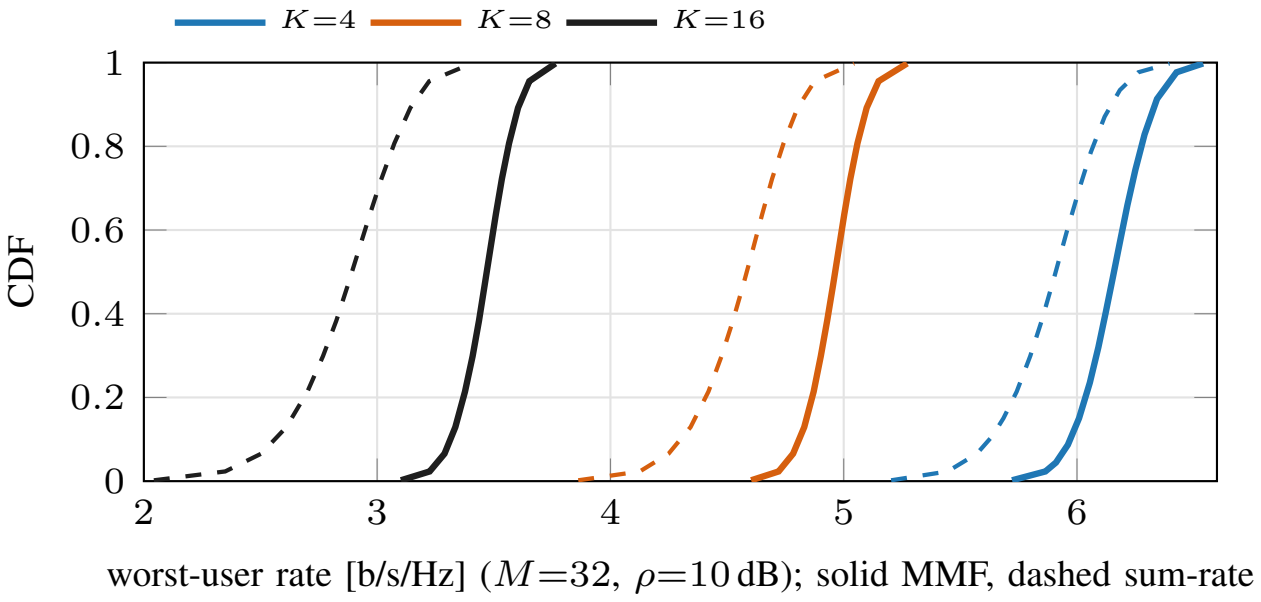
\section{Numerical Results}
\label{sec:sims}
Throughout, $K{=}4$ is the reference load and $K{=}8,16$ expose the load
dependence; unless stated otherwise $\rho{=}10$\,dB with i.i.d.\ Rayleigh fading,
and each caption states its own antenna sweep or fixed $M$. Means are over the
i.i.d.\ channel realizations stated in each caption; confidence intervals are
normal-approximation intervals $\hat\mu\pm1.96\,\hat\sigma/\sqrt{N}$, drawn where
they exceed the marker and tabulated where a claim rests on one. Every number
below is measured at the configuration stated beside it.
\begin{figure*}[tb]\centering
\begin{tikzpicture}
\begin{groupplot}[group style={group size=2 by 1,horizontal sep=1.0cm},width=0.92\columnwidth,height=4.75cm,grid=major,grid style={gray!22},tick label style={font=\scriptsize},label style={font=\scriptsize},title style={font=\scriptsize},legend style={font=\tiny,draw=none,fill=white,fill opacity=0.9,text opacity=1,at={(0.5,-0.25)},anchor=north,legend columns=-1},legend cell align=left]
\nextgroupplot[xlabel={CSI error radius $\epsilon$},ylabel={min-rate [b/s/Hz]},title={$K{=}4$: certified / achieved},ymin=4.0,ymax=6.3]
\addplot[CBlue,very thick,mark=*,mark size=1.3pt] coordinates {(0.0,6.1580) (0.05,6.0957) (0.1,5.9679) (0.2,5.5709) (0.3,5.0851) (0.5,4.1267)};\addlegendentry{certified (Thm.~\ref{thm:robust})}
\addplot[black!65,densely dotted,very thick,mark=triangle*,mark size=1.4pt] coordinates {(0.0,6.1580) (0.05,6.1308) (0.1,6.1033) (0.2,6.0476) (0.3,5.9907) (0.5,5.8735)};\addlegendentry{leakage ignored}
\addplot[CRed,dashed,very thick,mark=square*,mark size=1.3pt] coordinates {(0.0,6.1580) (0.05,6.1276) (0.1,6.0948) (0.2,6.0221) (0.3,5.9394) (0.5,5.7454)};\addlegendentry{achieved}
\nextgroupplot[xlabel={CSI error radius $\epsilon$},ylabel={shortfall [b/s/Hz]},title={leakage ignored $-$ achieved},ymin=-0.01,ymax=0.32]
\addplot[CBlue,very thick,mark=*,mark size=1.3pt] coordinates {(0.0,0.0) (0.05,0.00325) (0.1,0.00853) (0.2,0.02552) (0.3,0.05129) (0.5,0.12804)};\addlegendentry{$K{=}4$}
\addplot[COrange,very thick,mark=square*,mark size=1.3pt] coordinates {(0.0,0.0) (0.05,0.00529) (0.1,0.01364) (0.2,0.03988) (0.3,0.07882) (0.5,0.19128)};\addlegendentry{$K{=}8$}
\addplot[CBlack,very thick,mark=triangle*,mark size=1.4pt] coordinates {(0.0,0.0) (0.05,0.00930) (0.1,0.02359) (0.2,0.06705) (0.3,0.12909) (0.5,0.29724)};\addlegendentry{$K{=}16$}
\end{groupplot}
\end{tikzpicture}
\vspace{-0.2cm}
\caption{Robust MMF under imperfect CSI ($M{=}32$, $\rho{=}10$\,dB,
$4{\times}10^3$ channels). Left ($K{=}4$): certified rate of Thm.~\ref{thm:robust},
the rate under the adversarial radial error $\mathbf{e}_k{=}{-}\epsilon\mathbf{u}_k$,
and the leakage-free value it violates. Right: leakage-free value minus achieved
rate, versus $\epsilon$, for $K{=}4,8,16$.}
\label{fig:robust}
\end{figure*}
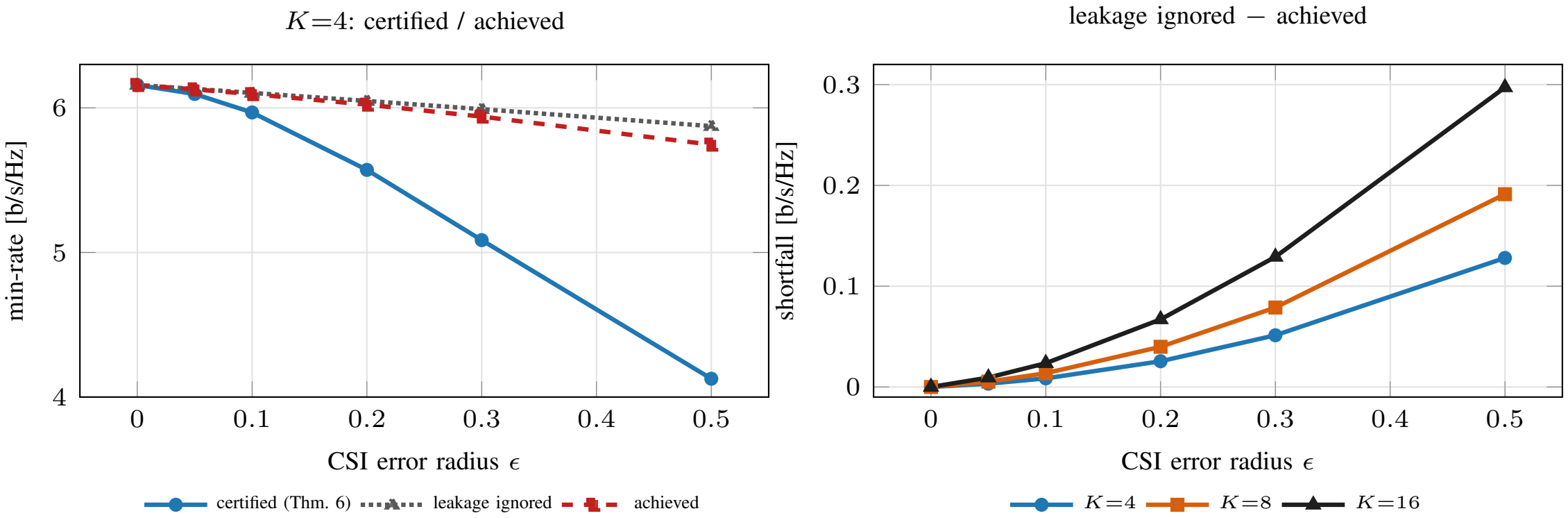
\begin{table}[t]
\caption{Penalty identity: measurement against prediction
(Fig.~\ref{fig:pen}). Each block is one measurement study;
sample sizes below.}
\label{tab:penalty}
\centering\scriptsize
\begin{threeparttable}
\scriptsize\setlength{\tabcolsep}{2.5pt}
\begin{tabular}{@{}lll@{}}
\toprule
Quantity & Measured & Predicted\\
\midrule
\multicolumn{3}{@{}l}{\itshape Identity and active set\tnote{a}}\\
\eqref{eq:identity}, all-active draws & equality to $4.4{\times}10^{-15}$ & exact\\
\eqref{eq:identity}, remaining draws & never violated & upper bound\\
Active set from Lem.~\ref{lem:active} & correct on every draw & exact\\
\midrule
\multicolumn{3}{@{}l}{\itshape Decay and constant\tnote{b}}\\
$\E[\Delt]$ at $M{=}32$ [b/s/Hz] & $0.0183$ & $0.0256$ (Thm.~\ref{thm:finite})\\
Log--log slope $M/\nu$\tnote{g}, $M\!\in\![5,256]$ & $-1.14$ / $-0.95$ & $-1$ (Thm.~\ref{thm:closed})\\
\quad restricted to $[5,64]$\tnote{e} & $-1.21$ / $-0.93$ & ---\\
$\nu\E[\Delt]$, $M{=}8/32/256$ & $0.483/0.532/0.540$ & $0.541$ (Thm.~\ref{thm:closed})\\
\quad relative deviation [\%] & $-10.7\,/\,{-}1.6\,/\,{-}0.2$ & ---\\
\quad within $5\%$ once & $\nu\ge13$ & ---\\
Mean over $M\!\in\![5,256]$ & $0.509$ & ---\\
\quad restricted to $M\!\in\![5,64]$\tnote{e} & $0.502$ & $0.504$ fitted~\cite{cordova2026cl}\\
$C_{\rm th}(K)$, $K{=}3,\ldots,20$, $\nu{=}100$ & within $0.8\%$\tnote{f} & $\frac{K-1}{2K\ln2}$\\
ZF-gain corr., $\nu{=}5/25/125$\tnote{c} & $0.138/0.042/0.008$ & $0.143/0.037/0.008$\\
\midrule
\multicolumn{3}{@{}l}{\itshape Validity window, $M{=}32$\tnote{d}}\\
All-active fraction, $\rho\!\ge\!-10$\,dB & $99.7\%$ & ---\\
$\nu\E[\Delt]$ over $[-10,30]$\,dB & within $2.9\%$ of $0.541$ & Thm.~\ref{thm:closed}\\
At $\rho\!=\!{-}20$\,dB: fraction, constant & $7.1\%$, $0.346$ & Rem.~\ref{rem:window}\\
\bottomrule
\end{tabular}
\begin{tablenotes}[flushleft]\scriptsize
\item[a] $2{\times}10^4$ draws of $K\!\in\![2,8]$, $M\!\in\![K,K{+}59]$,
$\rho\!\in\![-30,30]$\,dB; the active-set row a further $2{\times}10^4$ with
$M\!\in\![K,K{+}19]$, $\rho\!\in\![-30,20]$\,dB.
\item[b] Three studies sharing one configuration; $2{\times}10^4$ channel realizations per point, $\ge 8000$ for the $C_{\rm th}(K)$ row.
\item[c] $6{\times}10^{4}$ realizations per $\nu$; prediction $1/(\nu{+}2)$ from
Lem.~\ref{lem:cov}. 
\item[d] $2{\times}10^4$ channel realizations per SNR.
\item[e] The $M\!\in\![5,64]$ fit averages over the whole grid; the restricted
rows refit that window.
\item[f] $K{=}2$ is excluded as light-load: water-filling is not always
all-active there at $\rho{=}10$\,dB (undershoot $2.7\%$); the all-active
loads $K{\ge}3$ hold to $0.8\%$.
\item[g] Paired values: the slope of $\log\E[\Delt]$ against $\log M$, then
against $\log\nu$.
\end{tablenotes}
\end{threeparttable}
\end{table}
\subsection{Penalty Identity (Figs.~\ref{fig:pen}--\ref{fig:value},
Table~\ref{tab:penalty})}
\label{sec:sim_pen}
Table~\ref{tab:penalty} collects the measurements against their predictions;
three readings are of the essence. First, the identity~\eqref{eq:identity} holds with
equality exactly where Lem.~\ref{lem:active} predicts and is an upper bound
elsewhere, without exception in $4{\times}10^{4}$ realizations. The \emph{equality}
is a high-SNR statement (the all-active event holds above about $-10$\,dB in the
tested $K{=}4$, $M{=}32$ ensemble, Rem.~\ref{rem:window}), whereas the upper bound
$\Delt\!\le\!\log_2(\AM/\GM)$ and the finite-$M$ bound of Thm.~\ref{thm:finite} hold for
every $\rho\!>\!0$. Second, the penalty decays one order in $\nu$, matching
Thm.~\ref{thm:closed}, not the half-order $1/\sqrt{M}$ channel-hardening
scale~\cite{hochwald2004,bjornson2017} that Fig.~\ref{fig:pen}(a) draws for
reference. The gap to the constant shrinks with the array, from $10.7\%$ at
$\nu{=}5$ to $1.6\%$ at $\nu{=}29$. Third, the constant is
not tied to the reference load: across $K{=}2,\ldots,20$ the measured
$\nu\E[\Delt]$ stays within $0.8\%$ of the predicted value for $K\!\ge\!3$
(Fig.~\ref{fig:pen}(b)), and across $M$ it reaches $0.540$ at $M{=}256$, within
about $0.2\%$ of the limit (Fig.~\ref{fig:universal}).

\noindent\textbf{Value of fairness (Fig.~\ref{fig:value}).} At the reference load
$K{=}4$, $M{=}32$ the two operating points nearly coincide: the median worst-user
rate is $6.16$\,b/s/Hz under MMF against $5.91$ at the sum-rate point, a $0.25$
gap. The gap widens with load, to $0.38$ at $K{=}8$ ($4.96$ against $4.58$) and
$0.58$\,b/s/Hz at $K{=}16$ ($3.47$ against $2.89$): with more users sharing the
array, the sum-rate allocation starves the worst user, and the $5$th-percentile
worst-user rate is likewise higher under MMF (Fig.~\ref{fig:value}).

\subsection{Linear Precoding and Robustness
(Figs.~\ref{fig:robust}--\ref{fig:robmmse} and~\ref{fig:mmse}, Tables~\ref{tab:price_env} and~\ref{tab:rob})}
\label{sec:sim_rob}
Fig.~\ref{fig:mmse} and Table~\ref{tab:rob} answer four questions about the
precoders used in practice. The three designs take the unit-norm columns of
$\bfH^H(\bfH\bfH^H{+}\alpha\bfI)^{-1}$ with $\alpha{=}0$ for ZF, $\alpha{=}1/\rho$
for RZF and $\alpha{=}K/\rho$ for MMSE. For each one the MMR is the
exact value under optimal power control, found by the balancing method
of~\cite{schubert2004} and checked against the ZF closed form to machine
precision.

The first question is how far the regularized precoders depart from the ZF
floor. ZF is the worst of the three in the ensemble mean, but rarely by
much, and the gap closes as $\mathcal{O}(1/\rho)$ exactly as
Prop.~\ref{prop:practical} predicts (Table~\ref{tab:rob}). At $M{=}32$ and light
load ($K{=}4$) the MMSE$-$ZF gap falls by about an order of magnitude per $10$\,dB,
from $0.016$ to $0.0020$ to $0.0002$\,b/s/Hz over $\rho{=}0,10,20$\,dB; at heavy
load ($K{=}16$) it is larger and decays more slowly at first ($0.253$, $0.093$,
$0.012$\,b/s/Hz), and it shrinks with the array, to $0.02$\,b/s/Hz at $M{=}128$.
So at the massive-MIMO operating point ($M\!\ge\!32$, $\rho\!\ge\!10$\,dB) the
certified ZF floor is within a few thousandths of a b/s/Hz of the deployed MMSE
rate at light-to-moderate load, and within about a tenth even at the heaviest load
tested; the exact ZF penalty identity (Thm.~\ref{thm:identity}) describes the
practical precoder to the same order. The deterministic-equivalent SINRs confirm
the small gap: at $\beta{=}0.5$, $\rho{=}20$\,dB the measured ZF and RZF balanced
SINRs are both $100.9$, matching their common deterministic equivalent $100$
(Rem.~\ref{rem:de}), while the MMSE-optimal loading $\tilde\alpha{=}\beta/\rho$
gives $101.0$. The floor is conservative only when the array is both lightly loaded
and low-SNR.

The second question is whether the robust floor holds under imperfect CSI.
The leakage term of Thm.~\ref{thm:robust} is what turns it into a guarantee: the
leakage-aware rate was never violated across $K{=}4,8,16$, whereas the
leakage-free rate is violated on every channel at every $\epsilon\!\ge\!0.05$,
with a shortfall growing with the error radius and load---$0.13$, $0.19$, $0.30$\,b/s/Hz
at $\epsilon{=}0.5$ for $K{=}4,8,16$ (Fig.~\ref{fig:robust}, right). Ignoring the leakage is most
dangerous when the array is heavily loaded.

A third question is whether the universal constant (Thm.~\ref{thm:universal}),
which makes RZF and MMSE equivalent to ZF to $\mathcal{O}(1/M)$ under
\emph{perfect} CSI, also makes them interchangeable under \emph{imperfect} CSI.
It does not. Fig.~\ref{fig:robmmse} tracks the min rate of each precoder under the
radial error $\mathbf e_k{=}{-}\epsilon\mathbf u_k$ against the ZF floor; this is a
selected adversarial attack, not a certified worst case over all admissible errors
(certifying the latter for a regularized beam is a fractional QCQP\footnote{QCQP stands for Quadratically Constrained Quadratic Program} we do not solve),
so only the dashed ZF curve is the error-uniform certified floor of
Thm.~\ref{thm:robust}, the RZF/MMSE curves being achieved rates under this error. For
$K{=}8$ all three stay near the floor and RZF tracks ZF; MMSE only grazes below the
certified floor (about $0.03$\,b/s/Hz at $\epsilon{=}0.3$) while trailing ZF's own
achieved rate by about $0.12$. The violation is material at the heavy load
$K{=}16$, where MMSE sits about $0.14$\,b/s/Hz below the floor already at
$\epsilon{=}0.2$. The mechanism is the one the floor is built on: ZF nulls the
inter-user channels, so a bounded error enters the leakage only as $\epsilon^2$,
whereas MMSE's residual interference $|\hat{\bfh}_k^H\mathbf{w}_j|$ is perturbed as
$(|\hat{\bfh}_k^H\mathbf{w}_j|{+}\epsilon)^2$---a first-order amplification. The
regularization that is better under perfect CSI is thus not uniformly safe under
bounded errors: the ZF floor is a guarantee for ZF, not a lower envelope for the
family---the one place the three precoders genuinely part.

A fourth question is whether the precoder-invariant constant and the identity
survive away from the reference setting. The constant is not an artifact of the
reference $(K,c)$: across $K\!\in\!\{4,8,12,16\}$ and loadings $c\!\in\!\{1,4,16\}$
the measured $M^2\,\mathrm{rms}(\zeta_k)$ stays bounded and \emph{decreases} in $M$,
so the relative perturbation is $\mathcal O(M^{-2})$ and $\nu\E[\Delt_{\rm reg}]\!\to\!
C_{\rm th}(K)$ in every case (the $\mathcal O(M^{-2})$ constant grows with the loading
$c$, but the order does not). Spatial correlation leaves the identity untouched:
under exponential antenna correlation $R_{ij}\!=\!r^{|i-j|}$ the per-realization
error stays at machine precision ($\le\!4{\times}10^{-15}$) for $r$ up to $0.7$,
while the scaled mean penalty $\nu\E[\Delt]$ rises from $0.54$ ($r{=}0$) to $1.53$
($r{=}0.7$, $M{=}256$). The leading-order approximation of Rem.~\ref{rem:corr},
$C_{\rm th}(K)\Tr(\mathbf R^2)/M$, tracks this $r$-dependence to within $2\%$ at
$M{=}256$ and more loosely ($\sim\!5$--$9\%$ at $r{=}0.7$) at $M{=}64$---the identity
holds verbatim, the constant to leading order.

Finally, Table~\ref{tab:price_env} reports the relative price envelope $\E[S]\!=\!\E[\Delt/R^{\rm eq}]$
across load and SNR, a direct unconditional Monte-Carlo average over the full
population (every draw with $C_{\rm sum}^{\rm ZF}\!>\!0$, not conditioned on all-active
water-filling). At the massive-MIMO operating point ($M\!\ge\!32$, $\rho\!\ge\!10$\,dB)
it is about one percent or below, stays under $1.5\%$ across the entire $M{=}64$ grid,
and rises past a few percent only in the heavy-load low-SNR corner, peaking at
$8.45\%$ at $M{=}32$, $K{=}16$, $\rho{=}{-}5$\,dB. That corner is the single
configuration where water-filling is not all-active (only $13\%$ of draws), so there
the envelope is the direct Monte-Carlo value and the closed form
$C_{\rm th}(K)/(\nu\bar R)$---accurate to within $0.03$ absolute percent at every
in-regime cell---over-predicts ($9.1\%$ against the measured $8.45\%$).
\begin{table}[t]
\caption{Price of fairness $\E[S]{=}\E[\Delt/R^{\rm eq}]$ in percent, direct
unconditional Monte-Carlo over $2{\times}10^4$ i.i.d.\ Rayleigh channels per cell.}
\label{tab:price_env}
\centering\scriptsize\setlength{\tabcolsep}{5pt}\renewcommand{\arraystretch}{1.05}
\begin{threeparttable}
\begin{tabular}{@{}lcccccc@{}}
\toprule
& \multicolumn{3}{c}{$M{=}32$} & \multicolumn{3}{c}{$M{=}64$}\\
\cmidrule(lr){2-4}\cmidrule(lr){5-7}
$\rho$ [dB] & $K{=}4$ & $K{=}8$ & $K{=}16$ & $K{=}4$ & $K{=}8$ & $K{=}16$\\
\midrule
$-5$ & $1.08$ & $2.53$ & $8.45$\tnote{a} & $0.35$ & $0.65$ & $1.41$\\
$0$  & $0.61$ & $1.23$ & $3.76$ & $0.22$ & $0.37$ & $0.68$\\
$10$ & $0.30$ & $0.50$ & $1.12$ & $0.12$ & $0.18$ & $0.28$\\
$20$ & $0.20$ & $0.30$ & $0.58$ & $0.08$ & $0.12$ & $0.17$\\
\bottomrule
\end{tabular}
\begin{tablenotes}[flushleft]\scriptsize
\item[a] The only out-of-regime cell ($M{=}32$, $K{=}16$, $\rho{=}{-}5$\,dB): just
$13\%$ of draws are all-active, so the closed form $C_{\rm th}(K)/(\nu\bar R)$
over-predicts here ($9.1$ vs $8.45$). In every other cell water-filling is
essentially all-active and the closed form matches the Monte-Carlo value to within
$0.03$ (absolute percent).
\end{tablenotes}
\end{threeparttable}
\end{table}
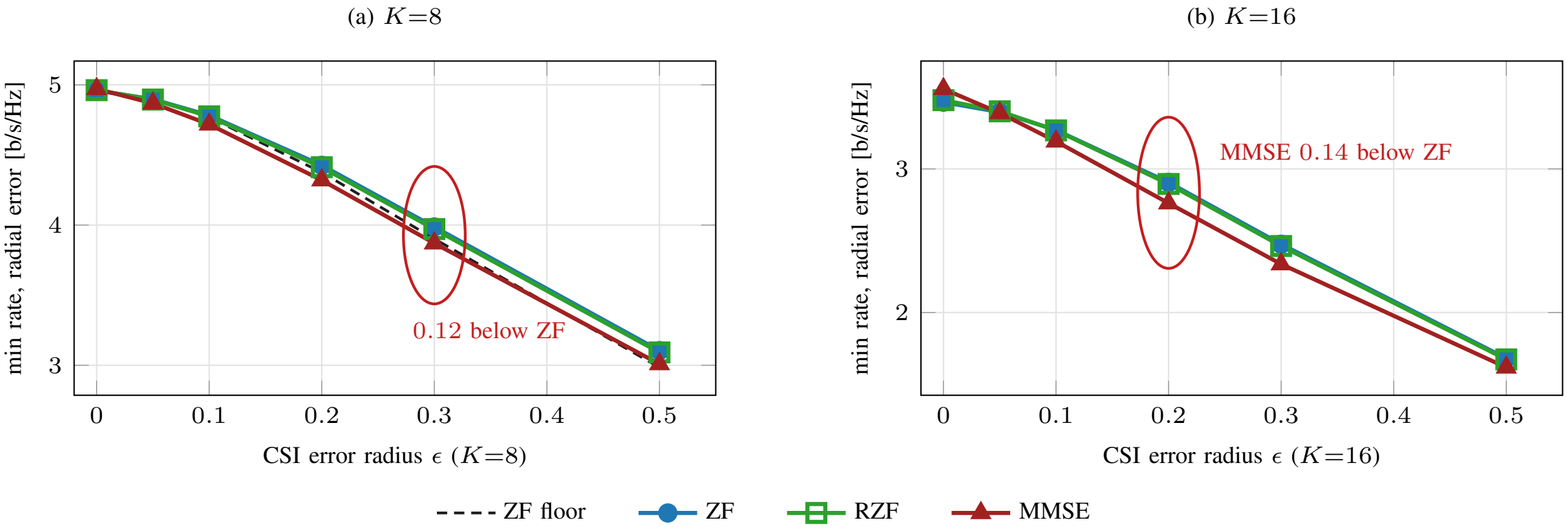
\begin{figure*}[t]
\centering
\centering
\begin{tikzpicture}
\begin{groupplot}[group style={group size=2 by 1,horizontal sep=2.1cm},
width=0.92\columnwidth,height=5.0cm,grid=major,grid style={gray!22},
tick label style={font=\scriptsize},label style={font=\scriptsize},title style={font=\scriptsize},
legend style={font=\scriptsize,draw=none,/tikz/every even column/.append style={column sep=0.45cm}}]
\nextgroupplot[xlabel={CSI error radius $\epsilon$ ($K{=}8$)},ylabel={min rate, radial error [b/s/Hz]},
  title={(a) $K{=}8$},xmin=-0.02,xmax=0.55,
  legend to name=leg:robmmse,legend columns=-1]
\addplot[CBlack,densely dashed,thick,no marks] coordinates {(0,4.9590)(0.05,4.8958)(0.1,4.7690)(0.2,4.3758)(0.3,3.9020)(0.5,2.9848)};\addlegendentry{ZF floor}
\addplot[CBlue,very thick,mark=*,mark size=2.2pt] coordinates {(0,4.9590)(0.05,4.8975)(0.1,4.7822)(0.2,4.4263)(0.3,3.9865)(0.5,3.1048)};\addlegendentry{ZF}
\addplot[CGreen,very thick,mark=square,mark size=2.6pt] coordinates {(0,4.9621)(0.05,4.8953)(0.1,4.7752)(0.2,4.4127)(0.3,3.9714)(0.5,3.0917)};\addlegendentry{RZF}
\addplot[colBP4,very thick,mark=triangle*,mark size=2.4pt] coordinates {(0,4.9711)(0.05,4.8684)(0.1,4.7183)(0.2,4.3200)(0.3,3.8703)(0.5,3.0088)};\addlegendentry{MMSE}
\draw[CRed,thick] (axis cs:0.3,3.928) ellipse [x radius=9pt,y radius=20pt];
\node[font=\scriptsize,CRed,anchor=west] at (axis cs:0.27,3.25) {$0.12$ below ZF};
\nextgroupplot[xlabel={CSI error radius $\epsilon$ ($K{=}16$)},ylabel={min rate, radial error [b/s/Hz]},
  title={(b) $K{=}16$},xmin=-0.02,xmax=0.55]
\addplot[CBlack,densely dashed,thick,no marks] coordinates {(0,3.4647)(0.05,3.3996)(0.1,3.2732)(0.2,2.8994)(0.3,2.4617)(0.5,1.6712)};
\addplot[CBlue,very thick,mark=*,mark size=2.2pt] coordinates {(0,3.4647)(0.05,3.3957)(0.1,3.2705)(0.2,2.9062)(0.3,2.4758)(0.5,1.6812)};
\addplot[CGreen,very thick,mark=square,mark size=2.6pt] coordinates {(0,3.4790)(0.05,3.4012)(0.1,3.2684)(0.2,2.8953)(0.3,2.4633)(0.5,1.6738)};
\addplot[colBP4,very thick,mark=triangle*,mark size=2.4pt] coordinates {(0,3.5573)(0.05,3.3896)(0.1,3.1919)(0.2,2.7615)(0.3,2.3371)(0.5,1.6179)};
\draw[CRed,thick] (axis cs:0.2,2.834) ellipse [x radius=9pt,y radius=22pt];
\node[font=\scriptsize,CRed,anchor=west] at (axis cs:0.235,3.12) {MMSE $0.14$ below ZF};
\end{groupplot}
\end{tikzpicture}\\[1mm]
\pgfplotslegendfromname{leg:robmmse}
\vspace{-0.15cm}
\caption{Per-user min rate under the radial CSI error
$\mathbf{e}_k{=}{-}\epsilon\mathbf{u}_k$ ($M{=}32$, $\rho{=}10$\,dB; $4{\times}10^4$
channels per point) for ZF, RZF and MMSE, against the certified error-uniform ZF
robust floor (dashed, Thm.~\ref{thm:robust}). The solid curves are achieved rates
under this one error, not certified worst cases over all admissible errors. Left
($K{=}8$) and right ($K{=}16$): MMSE falls \emph{below} the certified ZF floor---only
grazing it at $K{=}8$ (about $0.03$\,b/s/Hz, while trailing ZF's own rate by about
$0.12$) but materially at $K{=}16$ (about $0.14$)---because its residual interference
amplifies the error (Thm.~\ref{thm:robust} is a ZF guarantee, not a family-wide
floor).}
\label{fig:robmmse}
\end{figure*}
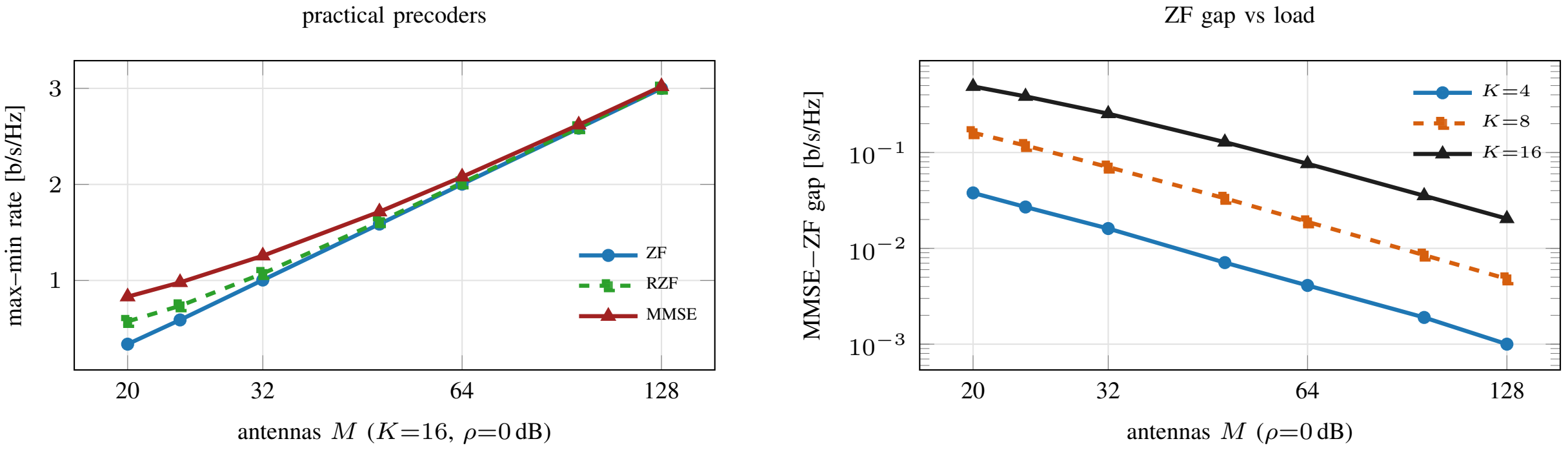
\begin{figure*}[tb]\centering
\begin{tikzpicture}
\begin{groupplot}[group style={group size=2 by 1,horizontal sep=2.1cm},
width=0.92\columnwidth,height=4.75cm,grid=major,grid style={gray!22},
tick label style={font=\scriptsize},label style={font=\scriptsize},title style={font=\scriptsize},legend cell align=left,
legend style={font=\scriptsize,draw=none,/tikz/every even column/.append style={column sep=0.45cm}
}
]
\nextgroupplot[xmode=log,log basis x=2,xtick={20,32,64,128},xticklabels={20,32,64,128},xlabel={antennas $M$ ($K{=}16$, $\rho{=}0$\,dB)},ylabel={max--min rate [b/s/Hz]},title={practical precoders},
legend style={at={(1,0.1)},anchor=south east,font=\tiny,draw=none,fill=none,fill opacity=0.9,text opacity=1}]
\addplot[CBlue,very thick,mark=*,mark size=1.3pt] coordinates {(20,0.3367) (24,0.5890) (32,1.0044) (48,1.5868) (64,2.0026) (96,2.5851) (128,2.9996)};\addlegendentry{ZF}
\addplot[CGreen,dashed,very thick,mark=square*,mark size=1.3pt] coordinates {(20,0.5732) (24,0.7358) (32,1.0724) (48,1.6120) (64,2.0155) (96,2.5904) (128,3.0024)};\addlegendentry{RZF}
\addplot[colBP4,very thick,mark=triangle*,mark size=1.5pt] coordinates {(20,0.8306) (24,0.9794) (32,1.2569) (48,1.7153) (64,2.0788) (96,2.6208) (128,3.0200)};\addlegendentry{MMSE}
\nextgroupplot[xmode=log,log basis x=2,xtick={20,32,64,128},xticklabels={20,32,64,128},ymode=log,xlabel={antennas $M$ ($\rho{=}0$\,dB)},ylabel={MMSE$-$ZF gap [b/s/Hz]},title={ZF gap vs load},legend style={at={(1,0.97)},anchor=north east,font=\tiny,draw=none,fill=none,fill opacity=0.9,text opacity=1}]
\addplot[CBlue,very thick,mark=*,mark size=1.3pt] coordinates {(20,0.0379) (24,0.0270) (32,0.0161) (48,0.0071) (64,0.0041) (96,0.0019) (128,0.0010)};\addlegendentry{$K{=}4$}
\addplot[COrange,dashed,very thick,mark=square*,mark size=1.3pt] coordinates {(20,0.1611) (24,0.1183) (32,0.0705) (48,0.0333) (64,0.0189) (96,0.0085) (128,0.0048)};\addlegendentry{$K{=}8$}
\addplot[CBlack,very thick,mark=triangle*,mark size=1.4pt] coordinates {(20,0.4893) (24,0.3854) (32,0.2542) (48,0.1284) (64,0.0764) (96,0.0354) (128,0.0204)};\addlegendentry{$K{=}16$}
\end{groupplot}
\end{tikzpicture}
\vspace{-0.15cm}
\caption{Practical linear precoders at $\rho{=}0$\,dB (MMR by exact
power control; $800$ channels). Left ($K{=}16$): regularization lifts ZF to RZF to
MMSE. Right: the MMSE-over-ZF gap (the ZF-floor slack) versus $M$ for $K{=}4,8,16$.}
\label{fig:mmse}
\end{figure*}
\begin{table}[t]
\caption{Optimal linear precoding and the robust floor
(Figs.~\ref{fig:robust} and~\ref{fig:mmse}). Rates in b/s/Hz.}
\label{tab:rob}
\centering
\begin{threeparttable}
\scriptsize\setlength{\tabcolsep}{4pt}
\begin{tabular}{@{}lccc@{}}
\toprule
& $K{=}4$ & $K{=}8$ & $K{=}16$\\
\midrule
\multicolumn{4}{@{}l}{\itshape MMSE$-$ZF max--min gap [b/s/Hz], $\rho{=}0$\,dB\tnote{a}}\\
$M{=}20$ & $0.038$ & $0.161$ & $0.489$\\
$M{=}32$ & $0.016$ & $0.070$ & $0.253$\\
$M{=}128$ & $0.001$ & $0.005$ & $0.020$\\
\multicolumn{4}{@{}l}{\itshape MMSE$-$ZF gap vs.\ SNR [b/s/Hz], $M{=}32$ ($\mathcal{O}(1/\rho)$)\tnote{a}}\\
$\rho{=}0$\,dB & $0.016$ & $0.070$ & $0.253$\\
$\rho{=}10$\,dB & $0.0020$ & $0.0121$ & $0.0928$\\
$\rho{=}20$\,dB & $0.0002$ & $0.0013$ & $0.0116$\\
RZF between ZF and MMSE\tnote{d} & \multicolumn{3}{c}{in all simulated ensemble means}\\
\midrule
\multicolumn{4}{@{}l}{\itshape Robust floor, $M{=}32$, $\rho{=}10$\,dB\tnote{b}}\\
Certified rate, $\epsilon{=}0$ & $6.16$ & $4.96$ & $3.47$\\
\quad at $\epsilon{=}0.5$ & $4.13$ & $2.99$ & $1.67$\\
Shortfall at $\epsilon{=}0.5$\tnote{c} & $0.13$ & $0.19$ & $0.30$\\
Violations of Thm.~\ref{thm:robust} & $0$ & $0$ & $0$\\
\bottomrule
\end{tabular}
\begin{tablenotes}[flushleft]\tiny
\item[a] Max--min rate by exact power control, $800$ realizations per point.
\item[b] $4{\times}10^3$ realizations per $\epsilon$; certified rate of
Thm.~\ref{thm:robust} under the radial error $\mathbf{e}_k{=}{-}\epsilon\mathbf{u}_k$.
\item[c] Leakage-free value minus achieved rate.
\item[d] Observed ordering of the ensemble-mean MMRs over the swept
$(K,M)$ grid; an empirical regularity, not a per-realization guarantee.
\end{tablenotes}
\end{threeparttable}
\end{table}
\section{Conclusion}
\label{sec:conc}
\emph{In massive MIMO the max--min fairness point is a safe default: the throughput
it costs is provably small, and known in closed form before the array is built.}
Three findings establish this. \emph{(i)~The price is a channel statistic, not a
design parameter.} Whenever water-filling serves every user, the per-user ZF
fairness penalty is \emph{exactly} the base-two logarithm of the
arithmetic-to-geometric-mean ratio of the inverse channel gains, independent of the
transmit SNR and of any optimization (Thm.~\ref{thm:identity}); its expectation
decays as $C_{\rm th}(K)/\nu$ with one large-array constant
$C_{\rm th}(K){=}(K{-}1)/(2K\ln2)$ (Thm.~\ref{thm:closed}) that, under perfect CSI,
also governs the regularized precoders used in practice (Thm.~\ref{thm:universal}).
\emph{(ii)~The relative price is a fraction of a percent, and provisionable without
simulation.} It obeys the exact identity $S{=}\Delt/R^{\rm eq}$
(Prop.~\ref{prop:sacrifice}) and decays as $\mathcal O(1/(\nu\log\rho))$
(Thm.~\ref{thm:price}): about $1\%$ at the massive-MIMO operating point
($M\!\ge\!32$, $\rho\!\ge\!10$\,dB), below $1.5\%$ across the $M{=}64$ grid, and large
only in the jointly adverse heavy-load low-SNR corner ($8.45\%$ at its worst). So
the antennas meeting an \emph{absolute} penalty target follow from a strict
finite-array count (Thm.~\ref{thm:finite}), and a \emph{relative}-price target from
a leading-order estimate (Cor.~\ref{cor:provision})---a formula either way, not a
numerical search. \emph{(iii)~Fairness stays certifiable under imperfect CSI, but
only for ZF.} The leakage-aware floor (Thm.~\ref{thm:robust}) is never violated,
while dropping its leakage term gives a rate violated on every channel tested; and
because regularization amplifies the channel error exactly where ZF nulls it, a
regularized beam can slip below the ZF floor under bounded errors even though it
matches ZF under perfect CSI (Fig.~\ref{fig:robmmse}).

Two boundaries delimit these results. The identity is exact only in the all-active
regime, whose SNR threshold tightens with the load---at $M{=}32$ nearly all draws
are all-active down to $-5$\,dB for $K{=}8$ but only about $13\%$ for
$K{=}16$, the one corner where the closed form over-predicts the direct
Monte-Carlo price (by about $8\%$); and the certified robust floor is conservative
(the trace leakage bound of Lem.~\ref{lem:robust}) and specific to ZF. Everything
else is algebraic in the realized gains, so the identity holds verbatim under
spatial correlation and heterogeneous fading; only the \emph{value} of the constant
is i.i.d.-specific, obeying the leading-order correction
$C_{\rm th}(K)\Tr(\mathbf R^2)/M$ (Rem.~\ref{rem:corr}). Proving that correction,
extending the constant to per-antenna-power, multi-cell~\cite{bjornson2017} and
low-resolution~\cite{jacobsson2017} front ends, and reaching \emph{non-linear}
precoding, dirty-paper coding and rate-splitting~\cite{joudeh2016}---where no
$\mathcal{O}(1/\rho)$ reduction to the ZF floor exists---are the natural next steps.
We have demonstrated to turn the
price of fairness from a quantity to be simulated case by case into a number known
before deployment, and makes the fair operating point, in massive MIMO, the one to
default to.

\section*{Acknowledgment}
\label{sec:ack}
The author thanks Prof.\ Dr.\ Leo van Biesen, with whom this line of work began more
than twenty years ago, and Prof.\ John Cioffi, for their advice, technical
discussions, and encouragement. In preparing this work the author used Claude
(Opus~4.8) to refactor and optimize the author's own Python code for the numerical
experiments of Sec.~\ref{sec:sims} and to typeset author-sketched figures into their
final form, and Gemini to assist a literature search. The author is solely responsible for the modeling choices,
derivations, results, and their interpretation.
\appendices
\section{Proofs}
\label{app:proofs}
\subsection{Proof of Lemma~\ref{lem:active}}\label{app:pf:active}
 With all users active, the water level is
$\mu\!=\!(1{+}\sum_jx_j/\rho)/K$, and all powers
$p_k\!=\!\mu{-}x_k/\rho$ are positive if and only if
$\mu\!>\!x_{\max}/\rho$, which rearranges to the stated condition.
\subsection{Proof of Theorem~\ref{thm:identity}}\label{app:pf:identity}
 Relax the power constraint $p_k\!\ge\!0$ to $p_k\!>\!{-}x_k/\rho$ (rates stay
well defined). The relaxed sum-rate maximizer has the common water level
$\mu$ of Lem.~\ref{lem:active} and rates
$r_k\!=\!\log_2(\rho g_k\mu)$, so
$\tfrac1KC_{\rm sum}^{\rm ZF}\le\tfrac1K\sum_k\log_2(\rho g_k)+\log_2\mu$,
with equality when the relaxed solution is feasible, i.e., under
Lem.~\ref{lem:active}. With $T\!=\!\sum_jx_j/\rho$, $\mu\!=\!(1{+}T)/K$ and
$\rMM(\RZF)\!=\!\log_2(1{+}1/T)$ (Remark~\ref{rem:dof}):
\[
\tfrac1K\textstyle\sum_k\log_2(\rho g_k)+\log_2\tfrac{1+T}{K}-\log_2\tfrac{1+T}{T}
=\log_2\tfrac{T\rho}{K}-\log_2\GM(\mathbf{x}),
\]
and $T\rho/K\!=\!\AM(\mathbf{x})$. When $\rho\!<\!\sum_j(x_{\max}{-}x_j)$ the relaxed
maximizer has $p_{\max}\!=\!\mu{-}x_{\max}/\rho\!<\!0$ and so lies strictly outside
$\{\mathbf{p}\!\ge\!\mathbf{0}\}$; by strict concavity of the sum rate and uniqueness
of its maximizer the constrained optimum is strictly smaller, so the bound
$\Delt\!\le\!\log_2(\AM/\GM)$ is strict there.
\subsection{Proof of Theorem~\ref{thm:finite}}\label{app:pf:finite}
 Take expectations in~\eqref{eq:identity}. By Jensen's inequality and
Remark~\ref{rem:dof},
$\E[\log_2\AM(\mathbf{x})]\!\le\!\log_2\E[x_1]\!=\!-\log_2(\nu{-}1)$ and
$\E[\log_2\GM(\mathbf{x})]\!=\!-\psi(\nu)/\ln2$; only the marginal distribution of
each $g_k$ is used, so no independence is needed. For the second inequality,
the digamma integral representation gives $\psi(\nu)\!<\!\ln\nu{-}1/(2\nu)$, and with
$u\!=\!1/(\nu{-}1)$ the elementary bound
$\ln(1{+}u)\!\le\!u(2{+}u)/[2(1{+}u)]$ yields
$\ln\nu{-}\ln(\nu{-}1){-}1/(2\nu)\!\le\!1/[2(\nu{-}1)]$. Almost-sure
convergence follows because $g_k/\nu\!\to\!1$ almost surely for each $k$ (under the natural partial-sum coupling), so
$\AM/\GM\!\to\!1$.
\subsection{Proof of Lemma~\ref{lem:cov}}\label{app:pf:cov}
 Project $\bfh_i,\bfh_j$ onto the orthogonal complement of the other $K{-}2$
channels, which has dimension $N{=}\nu{+}1$ and is independent of
$\bfh_i,\bfh_j$; in an orthonormal basis, the projections $\mathbf{a},\mathbf{b}$
are i.i.d.\ $\mathcal{CN}(\mathbf{0},\bfI_N)$, and
$g_i{=}\|\mathbf{a}\|^2{-}|\mathbf{a}^H\mathbf{b}|^2/\|\mathbf{b}\|^2$,
$g_j\!=\!\|\mathbf{b}\|^2{-}|\mathbf{a}^H\mathbf{b}|^2/\|\mathbf{a}\|^2$.
Decompose $\mathbf{a}$ along and orthogonal to $\mathbf{b}$:
$B{=}\|\mathbf{b}\|^2{\sim}\Gamma(N,1)$, $Y{=}|\mathbf{a}^H\mathbf{b}|^2/B{\sim}\Gamma(1,1)$
and $X\!=\!g_i\!\sim\!\Gamma(N{-}1,1)$ are independent, and $g_j{=}BX/(X{+}Y)$.
With $\zeta\!=\!X/(X{+}Y)\!\sim\!\mathrm{Beta}(N{-}1,1)$ independent of
$X{+}Y\!\sim\!\Gamma(N,1)$,
$\mathrm{Cov}(g_i,g_j)\!=\!\E[B]\big(\E[(X{+}Y)\zeta^2]{-}\E[X]\E[\zeta]\big)
\!=\!N\big(\tfrac{N(N-1)}{N+1}{-}\tfrac{(N-1)^2}{N}\big)\!=\!\tfrac{N-1}{N+1}$.
\subsection{Proof of Theorem~\ref{thm:closed}}\label{app:pf:closed}
 On the event $\mathcal{E}\!=\!\{\nu/2\!\le\!g_{\min},\,g_{\max}\!\le\!2\nu\}$,
$\sum_j(x_{\max}{-}x_j)\!\le\!2K/\nu\!<\!\rho$ for $\nu{>}2K/\rho$, so
Lem.~\ref{lem:active} holds, \eqref{eq:identity} is an equality, and
$\|\boldsymbol\delta\|_\infty{\le}1$ supplies the uniform Taylor constant in
\eqref{eq:quad}. Gamma Chernoff tails give $\Pr(\mathcal{E}^c)\!\le\!2Ke^{-c\nu}$,
and the exponential decay of those tails makes
$\E[(\log g_{\min}^{-1})^2]$ and $\E[(\log g_{\max})^2]$ grow only as
$\mathcal{O}((\log\nu)^2)$, so by Cauchy--Schwarz the $\mathcal{E}^c$ contribution to
$\nu\E[\Delt]$ is $o(1)$. On $\mathcal{E}$, exchangeability and Lem.~\ref{lem:cov}
give
$\E\big[\tfrac1K\sum_k(\delta_k{-}\bar\delta)^2\big]
=\tfrac{K-1}{K}\big(\tfrac1\nu{-}\tfrac{1}{\nu(\nu+2)}\big)
=\tfrac{K-1}{K}\cdot\tfrac{\nu+1}{\nu(\nu+2)}$, with
$\E\|\boldsymbol\delta\|^3\!=\!\mathcal{O}(\nu^{-3/2})$ controlling the cubic
remainder; the fourth-moment bound $\E[Q^2]\!=\!\mathcal{O}(\nu^{-2})$ for
$Q\!=\!\tfrac1K\sum_k(\delta_k{-}\bar\delta)^2$ makes
$\nu\E[Q\mathbf 1_{\mathcal{E}^c}]\!=\!o(1)$, so the conditioning is free.
Multiplying by $\nu/(2\ln2)$ and letting $\nu\!\to\!\infty$ gives~\eqref{eq:Cth_closed}.
\subsection{Proof of Proposition~\ref{prop:sacrifice}}\label{app:pf:sacrifice}
By definition $C_{\rm sum}^{\rm ZF}{=}KR^{\rm eq}$ and
$\Delt{=}R^{\rm eq}{-}\rMM(\RZF)$, so the numerator of~\eqref{eq:sacdef} is
$KR^{\rm eq}{-}K\rMM{=}K\Delt$. Dividing by $C_{\rm sum}^{\rm ZF}{=}KR^{\rm eq}$
gives $S{=}\Delt/R^{\rm eq}$. The all-active form follows from
Thm.~\ref{thm:identity}. In that regime $\Delt$ is SNR-independent while
$R^{\rm eq}$ increases in $\rho$, so $S$ is nonincreasing in $\rho$ and strictly
decreasing when $\Delt\!>\!0$; when all gains coincide, $\Delt\!=\!S\!=\!0$. For the
limit, $S\!=\!\Delt/R^{\rm eq}\!\le\!\Delt/\rMM(\RZF)$ with
$\rMM(\RZF)\!=\!\log_2(1{+}\rho/\sum_kx_k)\!>\!0$ almost surely and nondecreasing in
$M$; since $\Delt\!\to\!0$ almost surely (Thm.~\ref{thm:finite}), $S\!\to\!0$
almost surely.
\subsection{Proof of Corollary~\ref{cor:provision}}\label{app:pf:provision}
Equate the leading term of~\eqref{eq:price} to the target, $C_{\rm th}(K)/(\nu\bar
R){=}s$, and solve for $\nu$: $\nu{=}C_{\rm th}(K)/(s\bar R)$; substituting
$M{=}\nu{+}K{-}1$ yields~\eqref{eq:provision}. Because~\eqref{eq:price} is exact
only up to a $(1{+}o(1))$ factor, the resulting count is an asymptotic estimate,
not a finite-$M$ sufficient condition; Thm.~\ref{thm:finite} supplies a strict
count for the absolute penalty.
\subsection{Proof of Theorem~\ref{thm:price}}\label{app:pf:price}
By Prop.~\ref{prop:sacrifice}, $S{=}\Delt/R^{\rm eq}$ with
$R^{\rm eq}{=}\tfrac1KC_{\rm sum}^{\rm ZF}{>}0$, and $\bar R{=}\E[R^{\rm eq}]$.
Because $R^{\rm eq}$ is \emph{not} bounded away from zero pathwise---all gains can be
simultaneously small---we split on a fixed threshold rather than expand $1/R^{\rm eq}$
globally. Fix $r_0\!\in\!(0,\liminf_M\bar R)$ (any constant below the growing mean,
e.g.\ $r_0\!=\!\tfrac12\log_2(1{+}\rho/K)$), and let
$\mathcal A\!=\!\{R^{\rm eq}\!\ge\!r_0\}$.
\emph{Rare event $\mathcal A^c$.} Here some gain is small:
$R^{\rm eq}\!\ge\!\rMM\!=\!\log_2(1{+}\rho/\sum_kx_k)$, so $\mathcal A^c$ forces
$\sum_kx_k\!\ge\!\rho/(2^{r_0}{-}1)$, hence $g_{\min}\!\le\!t_0\!:=\!K(2^{r_0}{-}1)/\rho$,
a fixed level. Since $g_{\min}$ is the minimum of $K$ marginally $\Gamma(\nu,1)$ gains
and $\Pr(g_1\!\le\!t)\!=\!\gamma(\nu,t)/\Gamma(\nu)\!\le\!t^\nu/\Gamma(\nu{+}1)$,
\begin{equation*}
  \Pr(\mathcal A^c)\ \le\ K\,\Pr(g_1\!\le\!t_0)\ \le\ \frac{K\,t_0^{\nu}}{\Gamma(\nu{+}1)},
\end{equation*}
super-polynomially small in $\nu$---i.e.\ smaller than any inverse power $\nu^{-p}$:
by Stirling $\Gamma(\nu{+}1)\!\sim\!(\nu/e)^\nu\sqrt{2\pi\nu}$ outgrows the exponential
$t_0^{\nu}$, so the ratio decays like $(t_0 e/\nu)^{\nu}$.
On $\mathcal A^c$, $R^{\rm eq}\!\ge\!\rMM\!\ge\!c_0/\!\sum_kx_k$
for the small argument $\rho/\sum_kx_k$, so $\Delt/R^{\rm eq}\!\le\!c_0^{-1}\Delt\sum_kx_k$.
Two applications of the Cauchy--Schwarz (Hölder) inequality then give:
\begin{equation*}
  \E\!\big[\tfrac{\Delt}{R^{\rm eq}}\mathbf 1_{\mathcal A^c}\big]
  \le c_0^{-1}\big(\E[\Delt^2]\big)^{1/2}
  \big(\E[(\textstyle\sum_kx_k)^4]\big)^{1/4}\,\Pr(\mathcal A^c)^{1/4},
\end{equation*}
where the first factor bounds $\E[\Delt\sum_kx_k\mathbf 1_{\mathcal A^c}]$ and the
second splits $\E[(\sum_kx_k)^2\mathbf 1_{\mathcal A^c}]$ by Cauchy--Schwarz into the
fourth inverse-gain moment---finite for $\nu\!>\!4$ ($x_k\!=\!1/g_k$,
$g_k\!\sim\!\Gamma(\nu,1)$)---times $\Pr(\mathcal A^c)^{1/2}$. With
$\E[\Delt^2]\!=\!\mathcal O(\nu^{-2})$ and the super-polynomial $\Pr(\mathcal A^c)$,
this term is $o(1/\nu)$.

\emph{Bulk $\mathcal A$.} Here $1/R^{\rm eq}\!\le\!1/r_0$ is bounded, so with
$\tilde R{=}R^{\rm eq}{-}\bar R$ the second-order expansion of $1/R^{\rm eq}$ is valid
with a remainder controlled by $1/r_0^3$:
\begin{equation*}
  \E[S\mathbf 1_{\mathcal A}]
  =\frac{\E[\Delt\mathbf 1_{\mathcal A}]}{\bar R}
   -\frac{\E[\Delt\tilde R\,\mathbf 1_{\mathcal A}]}{\bar R^{2}}
   +\mathcal O\!\Big(\tfrac{\E[\Delt\tilde R^{2}\mathbf 1_{\mathcal A}]}{r_0^{3}}\Big).
\end{equation*}
We bound the corrections through the \emph{concentration of $R^{\rm eq}$}, not of
$\Delt$. The penalty has mean $\Theta(1/\nu)$ and variance $\Theta(1/\nu^{2})$
(by~\eqref{eq:quad}), so its coefficient of variation is $\Theta(1)$ and does
\emph{not} vanish; this is why we do not expand in $\Delt$. In contrast $R^{\rm eq}$,
an average of $K$ weakly correlated log-gains (Lem.~\ref{lem:cov}), has
$\operatorname{Var}(R^{\rm eq})\!=\!\mathcal O(1/\nu)$. By Cauchy--Schwarz
$|\E[\Delt\tilde R\mathbf 1_{\mathcal A}]|\!\le\!(\E[\Delt^2])^{1/2}
(\operatorname{Var}R^{\rm eq})^{1/2}\!=\!\mathcal O(\nu^{-3/2})$, a factor
$\mathcal O(\nu^{-1/2}/\bar R)$ below the leading term
$\E[\Delt]/\bar R\!=\!\Theta(1/(\nu\bar R))$. The cubic remainder is the one in the
display, $\E[\Delt\tilde R^{2}\mathbf 1_{\mathcal A}]$; by Cauchy--Schwarz
$\E[\Delt\tilde R^{2}]\!\le\!(\E[\Delt^2])^{1/2}(\E[\tilde R^4])^{1/2}
\!=\!\mathcal O(\nu^{-2})$, using $\E[\Delt^2]\!=\!\mathcal O(\nu^{-2})$ and the fourth
central moment $\E[\tilde R^4]\!=\!\mathcal O(\nu^{-2})$ (from $\operatorname{Var}
R^{\rm eq}\!=\!\mathcal O(1/\nu)$ with sub-exponential log-gains), a further
$\mathcal O(\nu^{-1/2})$ below the first correction.
Finally $\E[\Delt\mathbf 1_{\mathcal A}]\!=\!\E[\Delt]{-}\E[\Delt\mathbf 1_{\mathcal A^c}]$
with $\E[\Delt\mathbf 1_{\mathcal A^c}]\!\le\!(\E[\Delt^2]\Pr(\mathcal A^c))^{1/2}\!=\!o(1/\nu)$.
Combining the two parts, $\E[S]{=}\big(\E[\Delt]/\bar R\big)(1{+}o(1))$, and
$\nu\E[\Delt]\!\to\!C_{\rm th}(K)$ (Thm.~\ref{thm:closed}) yields~\eqref{eq:price};
the argument needs $R^{\rm eq}$ to concentrate, $\Delt$ to have a bounded second
moment, and a controlled inverse-moment tail, not $\Delt$'s relative fluctuation to
vanish.
For the SNR form, all-active water-filling sets
$p_k{=}\mu{-}x_k/\rho$ with $\mu{=}\tfrac1K(1{+}\sum_jx_j/\rho)$, so
$\rho p_kg_k{=}\rho\mu g_k{-}g_kx_k{+}\ldots$ and
$R^{\rm eq}{=}\tfrac1K\sum_k\log_2(1{+}\rho p_kg_k)
=\log_2(\rho/K){+}\tfrac1K\sum_k\log_2 g_k{+}\mathcal O(1/\rho)$; taking
expectations with $\E[\log_2 g_k]\!=\!\psi(\nu)/\ln2$ gives $\bar
R{=}\log_2(\rho/K){+}\psi(\nu)/\ln2{+}o(1)$, which is $\Theta(\log\rho)$ at high
SNR, hence $\E[S]{=}\mathcal O(1/(\nu\log\rho))$. \hfill$\square$
\subsection{Proof of Proposition~\ref{prop:mmse}}\label{app:pf:mmse}
 ZF with any power allocation is a linear precoder, so
$\rMM^\star\!\ge\!\rMM(\RZF)$. For the gap, use uplink--downlink
duality~\cite{schubert2004}: the optimal downlink beamformers are the MMSE
receive filters $\mathbf{v}_k\!\propto\!(\bfI{+}\bfH^H\mathbf{D}\bfH)^{-1}\bfh_k$
of a dual uplink ($\mathbf{q}\!\ge\!\mathbf{0}$, $\sum_kq_k\!\le\!\rho$,
$\mathbf{D}\!=\!\mathrm{diag}(\mathbf{q})$), with coinciding balanced SINRs. For
fixed full-row-rank $\bfH$, $\rMM(\RZF)$ gives $\gamma_{\rm
b}\!\ge\!\rho/\!\sum_k g_k^{-1}\!=\!\Theta(\rho)$; since the uplink
SINR of user $k$ is at most $q_k\|\bfh_k\|^2$, balancing forces
$q_k\!=\!\Theta(\rho)$ for every $k$, hence $q_{\min}\!=\!\Theta(\rho)$. On
$\mathrm{Range}(\bfH^H)$, $(\bfH^H\mathbf{D}\bfH)^{+}\!=\!\bfH^{\dagger}\mathbf{D}^{-1}(\bfH^{\dagger})^{H}$
sends $\bfh_k$ to $q_k^{-1}\bfH^{\dagger}\bm\iota_k$, with $\bm\iota_k$ the $k$-th
canonical basis vector, the \emph{unnormalized} ZF column (norm $q_k^{-1}g_k^{-1/2}$),
parallel to the unit ZF direction
$\mathbf{u}_k\!=\!\sqrt{g_k}\,\bfH^{\dagger}\bm\iota_k$; as $\mathbf{v}_k$ is
normalized, only this direction matters. The identity term in
$(\bfI{+}\bfH^H\mathbf{D}\bfH)^{-1}$ is a relative Neumann perturbation
$\mathcal{O}(\|\bfH^\dagger\|^2/q_{\min})\!=\!\mathcal{O}(1/\rho)$, so
$\mathbf{v}_k\!=\!\mathbf{u}_k{+}\mathcal{O}(1/\rho)$, giving signal gain
$g_k(1{+}\mathcal{O}(1/\rho))$ and interference $\mathcal{O}(1/\rho)$. The common
balanced SINR is the Perron root of the SINR coupling matrix and is a homogeneous,
relatively Lipschitz function of the gain data~\cite{schubert2004,wiesel2006}, so
these \emph{relative} $\mathcal{O}(1/\rho)$ perturbations change it by a factor
$1{+}\mathcal{O}(1/\rho)$: both precoders balance to $\gamma_{\rm b}\!=\!\Theta(\rho)$
and $\rMM^\star{-}\rMM(\RZF)\!=\!\log_2(1{+}\mathcal{O}(1/\rho))\!=\!\mathcal{O}(1/\rho)$.
The claim is a high-SNR expansion for fixed $\bfH$, with a constant set by the
smallest singular value of $\bfH$, not uniform over ill-conditioned channels.

\emph{Proof of Prop.~\ref{prop:practical}.} For $\alpha{=}c/\rho$, $\alpha\bfI$ is
an $\mathcal{O}(1/\rho)$ perturbation of $\bfH\bfH^H$ (eigenvalues
$\Theta(1)$ for fixed full-row-rank $\bfH$), so by the same Neumann estimate the
regularized directions are $\mathbf{w}_k^{\rm reg}\!=\!\mathbf{u}_k{+}\mathcal{O}(1/\rho)$,
with signal gain $g_k(1{+}\mathcal{O}(1/\rho))$ and $\mathcal{O}(1/\rho)$
interference. By the Lipschitz balancing fixed point, the MMR differs
from $\rMM(\RZF)$ by $\mathcal{O}(1/\rho)$, which is~\eqref{eq:practical}. As
$\rMM(\RZF)\!\le\!\rMM^{\rm reg}$ need not hold per realization for fixed $\alpha$,
the bound is two-sided; the ensemble-mean ordering is observed, not claimed per
channel. \hfill$\square$
\subsection{Proof of Theorem~\ref{thm:universal}}\label{app:pf:universal}
We prove $\E|\Delt_{\rm reg}-\Delt_{\rm ZF}|\!=\!o(1/\nu)$; with
$\nu\E[\Delt_{\rm ZF}]\!\to\!C_{\rm th}(K)$ (Thm.~\ref{thm:closed}) this gives
$\nu\E[\Delt_{\rm reg}]\!\to\!C_{\rm th}(K)$. The mechanism is that the loading
perturbs every ZF inverse gain by the same \emph{relative} order $\mathcal O(1/M^2)$,
derived exactly from the regularized beam, so the gain dispersion that $\Delt$
measures is left essentially unchanged.

\emph{Exact signal inverse-gain.} Let $\mathbf G\!=\!\bfH\bfH^H$,
$\mathbf Q\!=\!\mathbf G^{-1}$ (so $x_k^{\rm ZF}\!=\!Q_{kk}$), and
$\mathbf B\!=\!(\mathbf G{+}\alpha\bfI)^{-1}$. The unnormalized regularized beam of
user $k$ is $\bfH^H\mathbf B\bm\iota_k$ ($\bm\iota_k$ the $k$-th canonical basis
vector); its desired response is
$\bfh_k^H\bfH^H\mathbf B\bm\iota_k\!=\![\mathbf G\mathbf B]_{kk}\!=\!1{-}\alpha B_{kk}$
and its squared norm is $[\mathbf B\mathbf G\mathbf B]_{kk}\!=\![\mathbf B{-}\alpha\mathbf B^2]_{kk}$,
so the signal inverse-gain of the \emph{unit-norm} beam is exact:
\begin{equation}
  x_k^{\rm reg}=\frac{[\mathbf B-\alpha\mathbf B^2]_{kk}}{(1-\alpha B_{kk})^2}.
  \label{eq:xregexact}
\end{equation}

\emph{Relative perturbation is $\mathcal O(1/M^2)$.} Work on the event $\mathcal E$ of
App.~\ref{app:pf:closed} ($\nu/2\!\le\!g_{\min},g_{\max}\!\le\!2\nu$), where
$\lambda_{\min}(\mathbf G)\!=\!\Theta(M)$, so $\|\alpha\mathbf Q\|\!=\!\mathcal O(1/M)\!<\!1$
and the Neumann series $\mathbf B\!=\!\mathbf Q{-}\alpha\mathbf Q^2{+}\alpha^2\mathbf Q^3{-}\cdots$
converges. Substituting into~\eqref{eq:xregexact} and collecting orders,
\begin{equation}
\begin{aligned}
  x_k^{\rm reg}-x_k^{\rm ZF}
  &=2\alpha\big(Q_{kk}^2-[\mathbf Q^2]_{kk}\big)+\mathcal O(M^{-3})\\
  &=-2\alpha\textstyle\sum_{j\neq k}|Q_{kj}|^2+\mathcal O(M^{-3}),
\end{aligned}
  \label{eq:xregpert}
\end{equation}
where $Q_{kk}^2-[\mathbf Q^2]_{kk}=-\sum_{j\neq k}|Q_{kj}|^2$ ($\mathbf Q$ Hermitian)
and the $\alpha^2$ remainder $3Q_{kk}^3-6Q_{kk}[\mathbf Q^2]_{kk}+3[\mathbf Q^3]_{kk}$
is likewise $\mathcal O(M^{-3})$. The inverse Gram $\mathbf Q\!=\!(\bfH\bfH^H)^{-1}$
is inverse-Wishart with $M$ degrees of freedom, so $Q_{kk}\!=\!\Theta(1/M)$ with
$Q_{kk}\!\ge\!c/M$ on $\mathcal E$, and the off-diagonals
$Q_{kj}\!=\!-[\bfH\bfH^H]_{kj}/M^2{+}\cdots$ satisfy the inverse-Wishart moment bounds
$\E|Q_{kj}|^2\!=\!\mathcal O(M^{-3})$ and $\E|Q_{kj}|^4\!=\!\mathcal O(M^{-6})$ for
fixed $K$ (inverse-Wishart moments as $M\!-\!K\!\to\!\infty$; e.g.~\cite{couillet2011}).
The second gives the $L^2$ control and
the fourth bounds the quadratic remainder below; the right side of~\eqref{eq:xregpert}
is thus $\mathcal O(M^{-3})$ in $L^2$, and the \emph{relative} perturbation
$\zeta_k\!:=\!(x_k^{\rm reg}{-}x_k^{\rm ZF})/x_k^{\rm ZF}\!=\!\mathcal O(M^{-2})$ in
$L^2$, uniformly in $k$. The first-order term and the $\mathcal O(M^{-3})$ remainder
in~\eqref{eq:xregpert} are of the same order, so this fixes the leading $1/\nu$
constant only; it does not claim the $M^{-3}$ coefficient.

\emph{Signal-gain contribution to the penalty.} Since $\Delt{=}\log_2(\AM/\GM)$ is
minimized at equal gains, its log-gain gradient vanishes at the hardened point:
$\partial\Delt/\partial(\log x_k)\!=\!(K\ln2)^{-1}(x_k/\AM-1)
\!=\!(K\ln2)^{-1}(\delta_k-\bar\delta)+\mathcal O(\delta^2)$, which is
$\mathcal O(\nu^{-1/2})$ in $L^2$ (the ZF relative fluctuation, cf.~\eqref{eq:quad}).
With $\Delt_{\rm reg}^{\rm sig}\!=\!\log_2(\AM/\GM\ \text{of}\ \{x_k^{\rm ZF}(1+\zeta_k)\})$,
a first-order expansion gives $\Delt_{\rm reg}^{\rm sig}-\Delt_{\rm ZF}
\!=\!\sum_k(\partial\Delt/\partial\log x_k)\,\zeta_k+\mathcal O(\|\boldsymbol\zeta\|^2)$,
and Cauchy--Schwarz gives $\E|\partial_k\Delt\,\zeta_k|
\!\le\!(\E[(\partial_k\Delt)^2])^{1/2}(\E[\zeta_k^2])^{1/2}
{=}\mathcal O(\nu^{-1/2})\,\mathcal O(M^{-2}){=}\mathcal O(M^{-5/2})$, with a
quadratic remainder $\mathcal O(M^{-4})$ on $\mathcal E$. Hence
$\E|\Delt_{\rm reg}^{\rm sig}-\Delt_{\rm ZF}|\mathbf 1_{\mathcal E}\!=\!\mathcal O(M^{-5/2})\!=\!o(1/\nu)$.

\emph{Residual interference, via a uniform bound.} For $k\!\neq\!j$ the cross
response is $[\mathbf G\mathbf B]_{kj}\!=\!-\alpha B_{kj}\!=\!\mathcal O(M^{-3/2})$;
normalized by the beam norm $\Theta(M^{-1/2})$ this is a cross amplitude
$\mathcal O(1/M)$, so $A_{kj}\!=\!\mathcal O(1/M^2)$ and
$\rho\sum_{j\neq k}p_jA_{kj}\!=\!\mathcal O(1/M^2)$. The coupled
region~\eqref{eq:regregion} thus differs from the parallel ZF region by
$\mathcal O(1/M^2)$ per SINR coefficient; since $R^{\rm eq}_{\rm reg}$ and
$\rMM^{\rm reg}$ are maxima over the compact power simplex,
$|\max_{\mathbf p}f-\max_{\mathbf p}g|\!\le\!\max_{\mathbf p}|f-g|$ bounds each by that
same $\mathcal O(1/M^2)$; hence $\Delt_{\rm reg}\!=\!\Delt_{\rm reg}^{\rm sig}{+}\mathcal O(1/M^2)$.

\emph{Tail on $\mathcal E^c$.} We bound by moments. Each penalty is nonnegative with
$\Delt{\le}R^{\rm eq}{\le}\log_2(1{+}\rho\|\bfH\|_F^2)$, since a unit-norm beam has
gain $|\bfh_k^H\mathbf{w}_k|^2{\le}\|\bfH\|_F^2$. As $\|\bfH\|_F^2{\sim}\chi^2_{2KM}$,
this bound has a fourth moment growing only as $\E|\Delt_{\rm reg}{-}\Delt_{\rm ZF}|^4\!=\!
\mathcal O((\log M)^4)$, while $\mathcal E^c$ (loss of the smallest-eigenvalue lower
bound) has exponentially small probability $\Pr(\mathcal E^c)\!\le\!2K\,e^{-c\nu}$. By
Cauchy--Schwarz, $\E[|\Delt_{\rm reg}{-}\Delt_{\rm ZF}|^2\mathbf 1_{\mathcal E^c}]
\!\le\!(\E|\Delt_{\rm reg}{-}\Delt_{\rm ZF}|^4)^{1/2}\Pr(\mathcal E^c)^{1/2}
\!=\!\mathcal O((\log M)^2 e^{-c\nu/2})$, so its contribution to
$\E|\Delt_{\rm reg}{-}\Delt_{\rm ZF}|$ is $o(1/\nu)$.

\emph{Conclusion.} Combining, $\E|\Delt_{\rm reg}{-}\Delt_{\rm ZF}|
\!=\!\mathcal O(M^{-5/2}){+}\mathcal O(M^{-2})\!=\!o(1/\nu)$, so
$\nu\E[\Delt_{\rm reg}]\!\to\!C_{\rm th}(K)$. The expansion $\|\alpha\mathbf Q\|\!<\!1$
fails only when $\alpha\!\sim\!\lambda_{\min}(\mathbf G)$ ($\alpha\rho\!\sim\!M$, the
matched-filter regime excluded in the statement). \hfill$\square$
\subsection{Proof of Lemma~\ref{lem:robust}}\label{app:pf:robustlem}
 Signal: $|\bfh_k^H\mathbf{u}_k|\!\ge\!\sqrt{\hat g_k}{-}\|\mathbf{e}_k\|$.
Leakage: since $\hat{\bfh}_k^H\mathbf{u}_j\!=\!0$,
$\sum_{j\neq k}p_j|\bfh_k^H\mathbf{u}_j|^2
\!=\!\mathbf{e}_k^H\big(\sum_{j\neq k}p_j\mathbf{u}_j\mathbf{u}_j^H\big)\mathbf{e}_k
\!\le\!\epsilon^2\sum_{j\neq k}p_j\!\le\!\epsilon^2$, using
$\lambda_{\max}(\cdot)\!\le\!\Tr(\cdot)$ and $\|\mathbf{u}_j\|\!=\!1$.
Convexity and compactness are those of $\RZF$.
\subsection{Proof of Theorem~\ref{thm:robust}}\label{app:pf:robustthm}
 The robust region of Lem.~\ref{lem:robust} has the same sum-power ZF structure as
$\RZF$ with each gain $g_k$ replaced by its robust surrogate $a_k$ and $\rho$ by
$\tilde\rho$, so its MMR is the equal-rate closed form of
Rem.~\ref{rem:dof}, $\rMM^{\rm rob}\!=\!\log_2(1{+}\tilde\rho/\sum_k a_k^{-1})$
when $\min_k a_k{>}0$, and $0$ otherwise.
\bibliographystyle{IEEEtran}
\bibliography{references_tcomm}
\end{document}